\documentclass[a4paper,11pt]{article}
\usepackage{jcappub}
\usepackage[utf8]{inputenc}
\usepackage[english]{babel}
\usepackage{amsmath}
\usepackage{amssymb}
\usepackage{graphicx}
\usepackage{xcolor}
\usepackage{hyperref}

\newcommand{\eps}{\varepsilon}

\renewcommand{\bar}[1]{\mkern1mu\overline{\mkern-1mu#1\mkern-1mu}\mkern1mu}

\newcommand{\bea}{\begin{equation}\begin{aligned}}
\newcommand{\eea}{\end{aligned}\end{equation}}

\newcommand{\mdp}{m_{\gamma'}}
\newcommand{\rhodm}{\rho_{\rm DM}}
\newcommand{\vdm}{v_{\rm DM}}
\newcommand{\Lsun}{L_\odot}
\newcommand{\Rsun}{R_\odot}
\newcommand{\Msun}{M_\odot}
\newcommand{\gcc}{\,{\rm {GeV}/\rm{cm}^{3}}}

\definecolor{darkgreen}{RGB}{0,100,0}
\definecolor{brown}{RGB}{107, 62, 30}
\definecolor{cgcolor}{RGB}{0,128,160}

\hypersetup{colorlinks=true, linkcolor=blue, filecolor=magenta,urlcolor=cyan,}

\begin{document}

\title{
Pulsating stars as detectors of meV dark photon dark matter
}

\author[a]{Jae Hyeok Chang,}
\author[a]{Kylar Greene,}
\author[a]{Taegyu Kang,}
\author[a,b]{Hyung Do Kim,}
\author[a]{and Jaeyoung Park}

\affiliation[a]{Center for Theoretical Physics\\
Department of Physics and Astronomy,
Seoul National University, Seoul 08826, Korea}
\affiliation[b]{Particle Theory and Cosmology Group, Center for Theoretical Physics of the Universe, Institute for Basic Science (IBS), Daejeon, 34126, Korea}

\emailAdd{jhchang056@snu.ac.kr}
\emailAdd{kylar.cosmo@pm.me}
\emailAdd{tgkang@snu.ac.kr}
\emailAdd{higgs@snu.ac.kr}
\emailAdd{rsl958@snu.ac.kr}

\abstract{
We investigate pulsating stars as probes of dark photon dark matter through resonant absorption in their envelopes. For dark photon masses in the meV range, the resonance can lie in the partial ionization layers responsible for pulsation driving, allowing the dark photon mass to select the location of stellar heating. Using Modules for Experiments in Stellar Astrophysics (MESA) with time-dependent convection, we calculate the nonlinear pulsation response of classical Cepheids, RR Lyrae stars, and type II Cepheids, including both resonant absorption and dark photon emission. At a benchmark dark matter density of $10^5\,\mathrm{GeV/cm^3}$ and a kinetic mixing parameter of $\varepsilon=10^{-9}$, the luminosity amplitude of the classical Cepheid model changes at the percent level, while its period and mean radius respond more weakly. The absorbed power scales with the ambient dark matter density, motivating searches with classical Cepheids near the Galactic center. $\omega$ Centauri may have retained a centrally concentrated dark matter halo, making its RR Lyrae stars and type II Cepheids promising targets for testing this density dependence within a single stellar system. We estimate the observational precision and sample sizes required to detect changes in pulsation properties. An exploratory Mira envelope calculation also suggests that cooler variables with extended envelopes may offer greater sensitivity. Our projections indicate that pulsating stars in sufficiently dense dark matter environments could probe kinetic mixing below existing solar bounds in the meV mass range.
}

\maketitle
\flushbottom

\section{Introduction}
\label{sec:intro}

The gravitational evidence for dark matter (DM) is overwhelming~\cite{Bertone:2004pz,Planck:2018vyg}, yet its particle identity remains unknown. Light dark photons are well-motivated DM candidates because inflationary fluctuations can account for the observed DM abundance without requiring thermal equilibrium with ordinary matter~\cite{Graham:2015rva}. The dark photon is the massive gauge boson of a new $U(1)'$, providing a minimal vector extension of the Standard Model (SM). At low energies, kinetic mixing with the photon provides an interaction with electrically charged SM particles~\cite{Okun:1982xi,Holdom:1985ag}. Its mass $\mdp$ and kinetic mixing parameter $\varepsilon$ determine how dark photon DM (DPDM) interacts with ordinary matter and which observations can detect it.

The meV mass range is particularly interesting for DPDM searches. Existing constraints arise from stellar energy loss~\cite{An:2013yfc,Redondo:2013lna,Vinyoles:2015aba}, searches for solar dark photons~\cite{An:2020bxd,XENON:2021qze}, and cosmological effects that depend on dark photons constituting DM~\cite{Caputo:2021eaa}. A recent analysis has shown that nonlinear plasma dynamics suppress the resonant energy transfer underlying a class of cosmological bounds, substantially weakening those bounds and reopening previously excluded parameter space~\cite{Hook:2025pbn}. Stellar production and solar dark photon searches continue to constrain the interaction independently of the ambient DPDM abundance. A complementary search that responds directly to this abundance would therefore provide a way to test the DM hypothesis in this mass range. The interpretation of stellar production bounds can also change if particle masses or couplings depend on the surrounding medium~\cite{DeRocco:2020xdt}, providing further motivation for searches in different environments.

Stars have long been used to constrain weakly interacting particles through their emission from stellar interiors and the resulting changes in stellar structure and evolution~\cite{Raffelt:1996wa}. If these particles constitute DM, heating by the ambient DM population provides a complementary probe whose signal depends on the local DM density~\cite{Moskalenko:2007ak,Spolyar:2007qv,Scott:2008ns,Baryakhtar:2017dbj,Lopes:2021jcy,Ganguly:2025ffb}. Pulsating stars are promising targets because their periods and light curves can respond to additional heating. In particular, the extensively calibrated Cepheid period--luminosity relation provides a reference against which departures induced by DM heating can be tested~\cite{Riess:2021jrx,Ripepi:2022yad,breuval2022improved}. The response also depends on where the energy is deposited. In classical Cepheids, opacity changes in partial ionization layers of the envelope drive pulsations outside the nuclear burning core~\cite{Zhevakin:1963dz,Catelan:2015}. Heating in these layers can affect the balance between pulsation driving and damping even when the additional power is small compared with the total stellar luminosity. Cepheids have also been investigated as probes of physics beyond the SM through the effects of additional cooling or heating on stellar evolution~\cite{Friedland:2012hj,Anderson:2024sfq,Croon:2025aof}. In particular, heating from captured DM annihilation can suppress blue loops and prevent stars from reaching the Cepheid phase~\cite{Croon:2025aof}.

Here we investigate whether stars with established pulsations can serve as detectors of DPDM through resonant absorption in their pulsation driving layers. In a stellar plasma, dark photons can resonantly convert into electromagnetic excitations where the local plasma frequency $\omega_p$ matches $\mdp$~\cite{An:2023wij}. If these excitations thermalize locally, the absorbed DM energy heats the material near the resonant layer. For dark photon masses in the meV range, this layer can overlap the He II partial ionization zone that drives classical Cepheid pulsations, depending on the stellar envelope profile. This overlap allows energy to be deposited directly in the region responsible for pulsation driving, with the dark photon mass selecting the location of the heating. We examine how this localized energy deposition changes the pulsation properties. The same approach applies to RR Lyrae stars and type II Cepheids, whose pulsations are also driven by partial ionization in their envelopes~\cite{Catelan:2015}, with the relevant dark photon masses determined by their envelope profiles.

The strength of the heating depends directly on the ambient DM density, motivating searches for pulsating stars in environments where DM is concentrated. The Galactic Center is a natural candidate, where the growth of the central supermassive black hole may further enhance the DM density, with the resulting profile depending on the dynamical history of the region~\cite{Gondolo:1999ef,Ullio:2001fb}. Classical Cepheids have been identified in the nuclear stellar disk~\cite{matsunaga2011three,matsunaga2015kinematics}, providing potential targets for this search. Strong dust extinction and stellar crowding complicate the identification of individual pulsators and precise measurements of their light curves. Near-infrared observations nevertheless provide access to this region, and surveys such as the Roman Galactic Bulge Time Domain Survey offer opportunities to discover additional variable stars and improve their characterization~\cite{Zasowski:2025gki}. The Galactic Center therefore remains an important target as the observed population and the available time series expand.

A complementary setting with more favorable observational conditions is $\omega$ Centauri. Its proximity and lower foreground extinction, together with its rich population of RR Lyrae stars and type II Cepheids, make it particularly promising for searches for changes in pulsation properties. Extensive observations already provide well-sampled light curves for its RR Lyrae population~\cite{braga2018rr}. Its proposed origin as the remnant nucleus of a disrupted dwarf galaxy motivates the possibility of retained DM~\cite{Bekki:2003qw,Pfeffer_2021}. Dynamical models allow a centrally concentrated DM component, although the nature of the inferred non-luminous mass remains uncertain~\cite{Evans:2021bsh,Banares-Hernandez:2015kft}. If such a component is present, the variation in DM density across the cluster would allow comparisons of stars exposed to different heating rates within a system at a common distance. We consider $\omega$ Centauri and the Galactic Center as candidate environments and discuss the assumptions about their DM distributions in Sec.~\ref{sec:environments}.

We quantify the stellar response using Modules for Experiments in Stellar Astrophysics (MESA)~\cite{paxton2011modules,paxton2013modules,paxton2015modules,Paxton:2017eie,paxton2019modules,MESA:2022zpy}, with time-dependent convection~\cite{farag2026self} and resonant energy deposition included in the stellar energy equation. For each stellar class, we evolve a reference model without dark photon effects until it reaches a stable pulsation cycle and then introduce absorption and emission. This procedure isolates the response of existing pulsations to added dark photon energy exchange. At a benchmark DM density of $\rho_{\rm DM}=10^5\,\mathrm{GeV/cm^3}$ and an incident speed of $100\,\mathrm{km/s}$, with gravitational focusing neglected, the luminosity amplitude of the classical Cepheid model decreases by up to $1.3\%$ for $\eps=10^{-9}$, while its period, mean radius, and mean luminosity show smaller fractional changes. The sign of the amplitude change depends on the location of the resonant layer relative to the pulsation driving region. The RR Lyrae and type II Cepheid models exhibit smaller, sub-percent amplitude changes. When resonant conversion saturates, the deposited power becomes insensitive to kinetic mixing and is controlled by the incident DM energy flux and the geometry of the resonant layer. Consequently, at fixed stellar properties and DM velocities, increasing the kinetic mixing cannot compensate for a lower DM density once conversion has saturated.

These results identify the conditions under which pulsating stars could become useful DPDM detectors. The benchmark density is substantially higher than the local Galactic halo density and represents an assumed environment for evaluating the signal. The predicted changes are comparable to or smaller than the uncertainties associated with individual stars, motivating statistical comparisons of stellar populations and careful control of astrophysical systematics. We estimate the sample sizes and observational precision needed to test these effects and compare the projected sensitivity with existing dark photon constraints. The density needed to obtain competitive sensitivity depends on the stellar class and observable, as well as on observational and modeling uncertainties. A percent-level response in a benchmark model therefore does not by itself establish sensitivity beyond existing bounds. Obtaining a new exclusion limit from stellar observations will require an analysis of an actual target or target population, including its stellar properties, observational uncertainties, and DM distribution.

We also explore the prospects of Mira variables, whose extended envelopes can intercept a larger DM energy flux and whose abundance in the Galactic Center makes them attractive observational targets. An illustrative envelope model yields heating at the few percent level relative to the stellar luminosity for the same benchmark density. This estimate motivates extending the search to cooler pulsators. A stable nonlinear pulsation calculation is needed to determine their full response to dark photon absorption.

The paper is organized as follows. Section~\ref{sec:absorption} describes resonant absorption of DPDM and the associated stellar energy exchange. Section~\ref{sec:environments} examines candidate environments and their DM density distributions. Section~\ref{sec:sim} presents the reference stellar models and numerical methods, and Section~\ref{sec:results} presents the pulsation responses and illustrative projected sensitivity in comparison with existing constraints. Section~\ref{sec:discussion} discusses observational strategies, astrophysical systematics, environmental dependence of dark sector parameters, and extensions to other stars and DM environments. We summarize our conclusions in Section~\ref{sec:summary}. Appendix~\ref{sec:supp} provides supplementary stellar results and envelope profiles, while Appendices~\ref{app:pulsation} and~\ref{app:stats} give the background on stellar pulsation and the statistical estimates used in this work.

\section{Resonant absorption and heating in pulsating stars}
\label{sec:absorption}

In this section, we establish how resonant absorption of DPDM produces a localized heat source in a stellar envelope. We first specify the dark photon model and resonance condition, derive the deposited power, and discuss how this heating can affect stellar pulsations. We then describe dark photon emission and its inclusion in the numerical calculations.

\subsection{Dark photon model and resonance condition}
\label{sec:absorption:model}

We consider the low energy dark photon Lagrangian~\cite{Fabbrichesi:2020wbt},
\begin{equation}
\mathcal{L}\supset-\frac14F_{\mu\nu}F^{\mu\nu}-\frac14F'_{\mu\nu}F'^{\mu\nu}-\frac{\eps}{2}F_{\mu\nu}F'^{\mu\nu}+\frac12\mdp^2A'_\mu A'^\mu,
\end{equation}
where $A_\mu$ and $A'_\mu$ denote the photon and dark photon fields, respectively, $F_{\mu\nu}=\partial_\mu A_\nu-\partial_\nu A_\mu$ and $F'_{\mu\nu}=\partial_\mu A'_\nu-\partial_\nu A'_\mu$ are their field strengths, and $\eps$ is the kinetic mixing parameter. The dark photon mass $\mdp$ can arise through either the Stueckelberg or dark Higgs mechanism. We adopt the Stueckelberg realization and assume that dark photons constitute the entire DM abundance. We further assume that no additional dark sector degrees of freedom participate in the stellar energy transfer considered here.

In a nonrelativistic, nondegenerate plasma, the plasma frequency is
\begin{equation}
\omega_p=\left(\frac{4\pi\alpha n_e}{m_e}\right)^{1/2}\simeq3.7\times10^{-11}\left(\frac{n_e}{1\,\mathrm{cm^{-3}}}\right)^{1/2}\mathrm{eV},
\label{eq:omegap}
\end{equation}
where $\alpha$ is the fine structure constant, $n_e$ is the electron number density, and $m_e$ is the electron mass. The plasma modifies the photon dispersion relation and resonantly enhances photon--dark photon mixing where $\omega_p=\mdp$. For nonrelativistic DPDM, conversion is therefore concentrated near a thin shell with resonant radius $R_{\rm res}$~\cite{An:2023wij}. The corresponding electron density is
\begin{equation}
n_e^{\rm res}\simeq7.3\times10^{14}\,\mathrm{cm^{-3}}\left(\frac{\mdp}{1\,\mathrm{meV}}\right)^2.
\label{eq:neres}
\end{equation}

For the benchmark mass $\mdp=1\,\mathrm{meV}$, the resonant density is approximately $7\times10^{14}\,\mathrm{cm^{-3}}$. This is comparable to electron densities of order $10^{15}\,\mathrm{cm^{-3}}$ encountered in the He II partial ionization layers of classical Cepheid envelopes. These layers drive stellar pulsations through their opacity response to compression~\cite{Zhevakin:1963dz,Catelan:2015}. A dark photon with a mass near a meV can therefore deposit energy directly in the pulsation driving region. RR Lyrae stars and type II Cepheids provide related targets, although the electron density in their driving layers differs with stellar structure and varies during the pulsation cycle. The relevant resonance locations and dark photon masses must consequently be determined from the individual envelope profiles.

To treat conversion as a local heat source, the resulting electromagnetic excitations must thermalize within the stellar layer. In the He II partial ionization layers considered here, their energy $\omega\simeq\mdp$ is far below the local temperature $T\sim4\,\mathrm{eV}$. The estimated photon absorption length, $\lambda_a\sim10^6\,\mathrm{cm}$, is much shorter than the characteristic thickness of the ionization layer, $\Delta r\sim10^9\,\mathrm{cm}$. We therefore treat the converted energy as thermalized locally.

\subsection{Conversion probability and deposited power}
\label{sec:absorption:power}

Consider an isotropic DPDM flux with energy density $\rho_{\rm DM}$ and a single incident speed $v_{\rm DM}$. For an isolated resonance, the Landau--Zener approximation gives a single-crossing conversion probability $P_{\rm LZ}=1-e^{-\tau}$~\cite{Brahma:2023zcw}, where
\begin{equation}
\tau=\frac{\pi\varepsilon^2m_{\gamma'}}{v_r}\left|\frac{\partial\ln n_e}{\partial r}\right|_{\rm res}^{-1}.
\label{eq:tau}
\end{equation}
Here $r$ is the distance from the stellar center, $v_r$ is the magnitude of the radial velocity at the resonance, and $\tau$ is the conversion depth.

For a density profile that increases monotonically inward, a dark photon whose trajectory penetrates the resonant surface crosses it twice. Defining $\mu=|\cos\theta|$, where $\theta$ is the angle between the trajectory and the local radial direction, we have $v_r=v_{\rm DM}\mu$ and $\tau(\mu)=\tau_0/\mu$, with $\tau_0$ the conversion depth for radial incidence. Assuming that converted photons thermalize locally before the second crossing, the total absorption probability is
\begin{equation}
P(\mu)=\left(1-e^{-\tau_0/\mu}\right)+e^{-\tau_0/\mu}\left(1-e^{-\tau_0/\mu}\right)=1-e^{-2\tau_0/\mu}.
\end{equation}

For an isotropic incident population, the distribution of crossing angles is weighted by $2\mu\,d\mu$, giving the deposited power
\begin{equation}
L_{\rm DM}=\pi R_{\rm res}^2\rho_{\rm DM}v_{\rm DM}\int_0^1 2\mu\left(1-e^{-2\tau_0/\mu}\right)d\mu.
\label{eq:LDMfull}
\end{equation}
We neglect the small region of nearly tangential trajectories for which the two crossings merge and the isolated-resonance approximation breaks down~\cite{Brahma:2023zcw}.

We take $\rho_{\rm DM}$ to include all three dark photon polarization states and assume isotropic polarization populations. Within the nonrelativistic, isotropic-plasma approximation adopted here, we use the same leading-order resonant absorption probability for all three states. Since we calculate the total deposited energy, we do not insert an additional factor of $2/3$ associated with the transverse projection used in calculations of escaping radiation~\cite{An:2020jmf}.

Equation~\eqref{eq:LDMfull} has two useful limits. For $\tau_0\gg1$, conversion saturates and the deposited power approaches the geometric incident energy flux,
\begin{equation}
L_{\rm DM}^{\rm geo}=\pi R_{\rm res}^2\rho_{\rm DM}v_{\rm DM}\simeq41\,L_\odot\left(\frac{\rho_{\rm DM}}{10^5\,\mathrm{GeV/cm^3}}\right)\left(\frac{v_{\rm DM}}{100\,\mathrm{km/s}}\right)\left(\frac{R_{\rm res}}{80\,R_\odot}\right)^2.
\label{eq:Lgeo}
\end{equation}
This limit is independent of $\varepsilon$ and sets the maximum available heating power for the assumed incident flux.

For $\tau_0\ll1$, the angular integral approaches $4\tau_0$, yielding
\begin{align}
L_{\rm DM}^{\tau\ll1}
&=4\pi^2\varepsilon^2m_{\gamma'}\rho_{\rm DM}R_{\rm res}^2\left|\frac{\partial\ln n_e}{\partial r}\right|_{\rm res}^{-1}
\nonumber\\
&\simeq78\,L_\odot
\left(\frac{\varepsilon}{10^{-9}}\right)^2
\left(\frac{m_{\gamma'}}{1\,\mathrm{meV}}\right)
\left(\frac{\rho_{\rm DM}}{10^5\,\mathrm{GeV/cm^3}}\right)
\left(\frac{R_{\rm res}}{80\,R_\odot}\right)^2
\left(\frac{|\partial\ln n_e/\partial r|_{\rm res}}{10^{-12}\,\mathrm{cm}^{-1}}\right)^{-1}.
\label{eq:Lsmall}
\end{align}
The angular average and the two resonance crossings together give four times the estimate for a single crossing with radial incidence. At leading order in the conversion depth, the velocity dependence of the incident flux cancels that of the conversion probability.

The radial conversion depth is
\begin{equation}
\tau_0\simeq0.48
\left(\frac{\varepsilon}{10^{-9}}\right)^2
\left(\frac{m_{\gamma'}}{1\,\mathrm{meV}}\right)
\left(\frac{100\,\mathrm{km/s}}{v_{\rm DM}}\right)
\left(\frac{|\partial\ln n_e/\partial r|_{\rm res}}{10^{-12}\,\mathrm{cm}^{-1}}\right)^{-1}.
\label{eq:tau0num}
\end{equation}
For a classical Cepheid of mass $M=6\,M_\odot$, radius $R=80\,R_\odot$, and luminosity $L=5000\,L_\odot$, we take $R_{\rm res}\simeq R$, $|\partial\ln n_e/\partial r|_{\rm res}=10^{-12}\,\mathrm{cm}^{-1}$, $\rho_{\rm DM}=10^5\,\mathrm{GeV/cm^3}$, $v_{\rm DM}=100\,\mathrm{km/s}$, $m_{\gamma'}=1\,\mathrm{meV}$, and $\varepsilon=10^{-9}$. Equation~\eqref{eq:LDMfull} then gives
\begin{equation}
L_{\rm DM}\simeq31\,L_\odot,\qquad \frac{L_{\rm DM}}{L}\simeq6\times10^{-3}.
\label{eq:LDMbench}
\end{equation}
In the unsaturated regime, the fractional heating scales as $L_{\rm DM}/L\propto R_{\rm res}^2/[L\,|\partial\ln n_e/\partial r|_{\rm res}]$. Extended envelopes, modest stellar luminosities, and shallow electron density gradients therefore favor a larger fractional energy deposition.

For a normalized speed distribution $f(v)$ in the stellar rest frame, the deposited power is obtained by averaging Eq.~\eqref{eq:LDMfull} over speeds,
\begin{equation}
\langle L_{\rm DM}\rangle=\int_0^\infty f(v)L_{\rm DM}(v)\,dv,\qquad \int_0^\infty f(v)\,dv=1,
\label{eq:LDMvelavg}
\end{equation}
where both the incident flux and $\tau_0\propto1/v$ are evaluated at each speed. The weak-conversion result in Eq.~\eqref{eq:Lsmall} is consequently independent of the speed distribution at fixed density and stellar profile, whereas the saturated power is proportional to $\langle v\rangle$. For an isotropic Maxwellian distribution with one-dimensional velocity dispersion $\sigma$, the root-mean-square speed is $v_{\rm rms}=\sqrt{3}\sigma$ and $\langle v\rangle=\sqrt{8/(3\pi)}\,v_{\rm rms}$. Matching $v_{\rm rms}$ to the single incident speed therefore reduces the saturated power by about $8\%$. For the benchmark in Eq.~\eqref{eq:LDMbench}, averaging the full conversion probability with $v_{\rm rms}=100\,\mathrm{km/s}$ reduces the deposited power by about $10\%$, to approximately $28\,L_\odot$.

The stellar gravitational potential also changes the incident trajectories and their speeds at the resonance. To express this effect in terms of the ambient DM population, let $\rho_{\rm DM}^{\infty}$ and $v_\infty$ denote the density and incident speed far from the star. Conservation of energy and angular momentum gives the maximum impact parameter $b_{\max}$ for a trajectory intersecting the resonant surface,
\begin{equation}
b_{\max}^2=R_{\rm res}^2\left(1+\frac{v_{\rm esc}^2}{v_\infty^2}\right),
\end{equation}
where $v_{\rm esc}$ is the escape speed at $R_{\rm res}$. In the saturated-conversion limit, all trajectories entering this cross section deposit their energy, giving
\begin{equation}
L_{\rm DM}^{\rm sat,focus}=\pi R_{\rm res}^2\rho_{\rm DM}^{\infty}v_\infty\left(1+\frac{v_{\rm esc}^2}{v_\infty^2}\right).
\label{eq:LDMfocus}
\end{equation}
The enhancement relative to the unfocused geometric flux is thus $\mathcal{F}_{\rm focus}=1+v_{\rm esc}^2/v_\infty^2$. For the benchmark Cepheid, $v_{\rm esc}\simeq169\,\mathrm{km/s}$ near the surface, giving $\mathcal{F}_{\rm focus}\simeq3.9$ at $v_\infty=100\,\mathrm{km/s}$.

For a velocity distribution, the saturated focused power depends on both the mean speed and the mean inverse speed. Assuming an isotropic Maxwellian distribution far from the star and neglecting relative bulk motion between the star and the DM population~\cite{Leane:2022hkk}, we obtain
\begin{align}
\left\langle L_{\rm DM}^{\rm sat,focus}\right\rangle
&=\pi R_{\rm res}^2\rho_{\rm DM}^{\infty}\left(\langle v_\infty\rangle+v_{\rm esc}^2\left\langle\frac{1}{v_\infty}\right\rangle\right)
\nonumber\\
&=\pi R_{\rm res}^2\rho_{\rm DM}^{\infty}v_{\rm rms}\sqrt{\frac{8}{3\pi}}\left[1+\frac{3}{2}\left(\frac{v_{\rm esc}}{v_{\rm rms}}\right)^2\right].
\label{eq:LDMfocusavg}
\end{align}
Here $v_{\rm rms}=\sqrt{\langle v_\infty^2\rangle}$ refers to the ambient distribution. For $v_{\rm rms}=100\,\mathrm{km/s}$ and the benchmark escape speed, this average is approximately $26\%$ larger than the focused power for a single incident speed of $100\,\mathrm{km/s}$, because gravitational focusing gives greater weight to slower particles.

Equations~\eqref{eq:LDMfocus} and~\eqref{eq:LDMfocusavg} apply to the saturated-conversion regime. Away from saturation, gravitational focusing also modifies the radial resonance-crossing velocities and hence the conversion probabilities. Therefore, its effect cannot generally be incorporated by simply multiplying Eq.~\eqref{eq:LDMfull} by the saturated focusing factor $\mathcal{F}_{\rm focus}$. For an arbitrary conversion probability, the focused power is
\begin{equation}
\langle L_{\rm DM}^\text{focus}\rangle=\int_0^\infty f_{\rm{Max}}(v)\left(1+\frac{v_\text{esc}^2}{v^2}\right)\frac{v}{v_{\rm DM}}L_{\rm DM}(v_{\rm{DM}})\,dv \, ,
\label{eq:fullgf}
\end{equation}
where $v=v_\infty$ is the incident speed far from the star, $f_{\rm Max}(v)$ is the normalized Maxwellian speed distribution at infinity, and $\vdm=\sqrt{v_{\rm esc}^2+v^2}$ is the speed at the resonance. For a static, spherically symmetric potential and an incident distribution that is isotropic in the stellar rest frame, phase-space conservation keeps the distribution of inward-moving particles isotropic at the resonant surface, so the angular weighting in Eq.~\eqref{eq:LDMfull} remains valid.
The nonlinear pulsation calculations in Secs.~\ref{sec:results:cc} and~\ref{sec:results:compare} use Eq.~\eqref{eq:LDMfull} with a single incident speed of $100\,\mathrm{km/s}$ and neglect gravitational focusing. The velocity averages and focusing estimates above characterize how more general incident DM populations can modify the deposited power.

\subsection{Stellar pulsations and resonant heating}
\label{sec:sim:why}

The pulsations of classical Cepheids, RR Lyrae stars, and type II Cepheids are driven primarily by the $\kappa$ mechanism in the He II partial ionization zone, at temperatures $T\sim5\times10^4\,\mathrm{K}$~\cite{Zhevakin:1963dz,Cox_1980}. During compression, an increase in opacity temporarily impedes the outward radiative flux. The retained heat can then contribute mechanical work during expansion, sustaining the pulsation. As discussed in Sec.~\ref{sec:absorption:model}, the plasma frequency $\omega_p$ in these layers can lie in the meV range, depending on the stellar envelope profile. DPDM with $\mdp\simeq\omega_p$ can therefore be absorbed resonantly and deposit energy directly in the layers responsible for pulsation driving.

The absorbed power $L_{\rm DM}(t)$ calculated in Sec.~\ref{sec:absorption:power} enters the stellar energy equation through a local heating rate per unit mass, $\epsilon_{\rm DM}(m,t)$, where $m$ is the enclosed mass coordinate and $t$ is time. For a star of total mass $M$, the heating rate is normalized by
\[
    \int_0^M \epsilon_{\rm DM}(m,t)\,dm=L_{\rm DM}(t).
\]
The heating is concentrated near the instantaneous resonant layer. Its numerical implementation is described in Sec.~\ref{sec:sim}.

The effect of this energy input depends on its phase relative to the pulsation. We define the net heating rate per unit mass as $\dot q_{\rm net}\equiv\epsilon-\partial L_r/\partial m$, where $\epsilon$ is the local energy generation rate per unit mass including heating and cooling, and $L_r$ is the luminosity transported by radiation and convection through the corresponding mass shell. The source rate $\epsilon$ is distinct from the kinetic mixing parameter $\eps$. For a small-amplitude radial oscillation about a stationary stellar structure, the thermal contribution to the work over one cycle can be expressed as~\cite{Cox_1980}
\begin{equation}
    W\simeq\int_0^M dm\int_0^\Pi dt\,
    \frac{\delta T}{T_0}\,\delta\dot q_{\rm net},
    \label{eq:work}
\end{equation}
where $\Pi$ is the pulsation period, $T_0(m)$ is the temperature of the reference structure, and $\delta$ denotes a small oscillatory change measured while following the same stellar mass shell. The product $(\delta T/T_0)\delta\dot q_{\rm net}$ measures the correlation between temperature and heating variations. Heating during the hotter phase and cooling during the cooler phase contribute positive thermal work, while the opposite correlation produces damping. The nonlinear amplitude is determined by the full balance of driving and damping, including mechanical contributions from convection and viscosity. Further background is provided in Appendix~\ref{app:pulsation}.

Resonant absorption affects pulsations through both the mean heating and its modulation over a cycle. The mean energy input can modify the temperature and ionization structure of the envelope, shifting the partial ionization region and reshaping its opacity profile. This can alter the driving even when a given mass shell receives a constant heating rate. During pulsation, the resonance follows the fixed electron density $n_e^{\rm res}$ associated with a given $\mdp$ and therefore moves in both radius and enclosed mass. Variations in $R_{\rm res}$ and the electron density gradient modulate the absorbed power through Eq.~\eqref{eq:LDMfull}, while the motion of the resonant layer changes which mass shells receive that power. The contribution of this local heating to driving or damping depends on its phase relative to the temperature variation. The dark photon mass therefore controls the location of energy deposition and its coupling to the pulsation, whose response is quantified by the nonlinear calculations in Sec.~\ref{sec:results}.

\subsection{Dark photon emission}
\label{sec:absorption:cooling}

The same kinetic mixing that permits absorption also allows thermal production of dark photons inside the star. For sufficiently light dark photons, production is dominated by longitudinal modes~\cite{An:2013yua,Redondo:2013lna}. Assuming that the produced dark photons escape, the local energy-loss rate per unit volume in the nonrelativistic plasma and narrow resonance approximations is
\begin{equation}
    Q_{\rm cool}
    \simeq
    \frac{\eps^2\mdp^2}{4\pi}
    \frac{\omega_p^3}{e^{\omega_p/T}-1}
    \simeq
    \frac{\eps^2\mdp^2T\omega_p^2}{4\pi}.
    \label{eq:cool}
\end{equation}
Here $\omega_p$ and $T$ are the local plasma frequency and temperature, with $T$ expressed in energy units. The first expression assumes $\mdp\ll\omega_p$. This hierarchy is particularly well satisfied for meV dark photons in the hot stellar interior, which is expected to provide the dominant contribution to thermal emission. The emitted dark photons have energies close to the local plasma frequency, so their production is not restricted to the layer where $\omega_p=\mdp$. The second expression additionally assumes $\omega_p\ll T$ and follows by expanding the thermal occupation factor. Its accuracy depends on the ratio $\omega_p/T$ in the emitting regions. For our reference classical Cepheid model, we find $\omega_p/T\lesssim0.093$ throughout the profile. The profile can be found in Fig.~\ref{fig:cooling_approx_validity} of Appendix~\ref{app:mean_luminosity}.

The total luminosity carried away by the emitted dark photons is obtained by integrating the local energy-loss rate over the stellar volume,
\[
    L_{\gamma'}(t)=\int_{\star}Q_{\rm cool}\,dV,
\]
where $dV$ is a volume element and the emissivity is evaluated at time $t$. The corresponding positive cooling rate per unit mass is $\epsilon_{\rm cool}=Q_{\rm cool}/\rho_\star$, where $\rho_\star$ is the local stellar mass density. This cooling enters the specific energy source $\epsilon$ defined in Sec.~\ref{sec:sim:why} with a negative sign, alongside the positive contribution from $\epsilon_{\rm DM}$. Both absorption and emission are included in the nonlinear stellar calculations described in Sec.~\ref{sec:sim}.

For a fixed stellar profile, $L_{\gamma'}$ scales as $\eps^2\mdp^2$ and does not depend on the ambient DPDM density. It therefore continues to increase with kinetic mixing after $L_{\rm DM}$ has approached its geometric limit. Consequently, saturation of resonant absorption does not guarantee saturation of the full stellar response, since increasing $\eps$ can still enhance cooling and modify the stellar structure and pulsation.

\section{Pulsating stars in regions of high dark matter density}
\label{sec:environments}

The density dependence of the heating derived in Sec.~\ref{sec:absorption} motivates searches for pulsating stars in regions where DM may be concentrated. Using candidate DM profiles and observed stellar positions, we assess the DM densities that known pulsating stars in the Galactic center and $\omega$ Centauri may experience and their suitability as targets for this search. We also discuss how future discoveries in denser regions could extend the search and briefly consider other compact stellar systems including possible local enhancement.

\subsection{The Galactic center}
\label{sec:env:gc}

\begin{figure}[!t]
    \centering
    \includegraphics[width=0.85\linewidth]{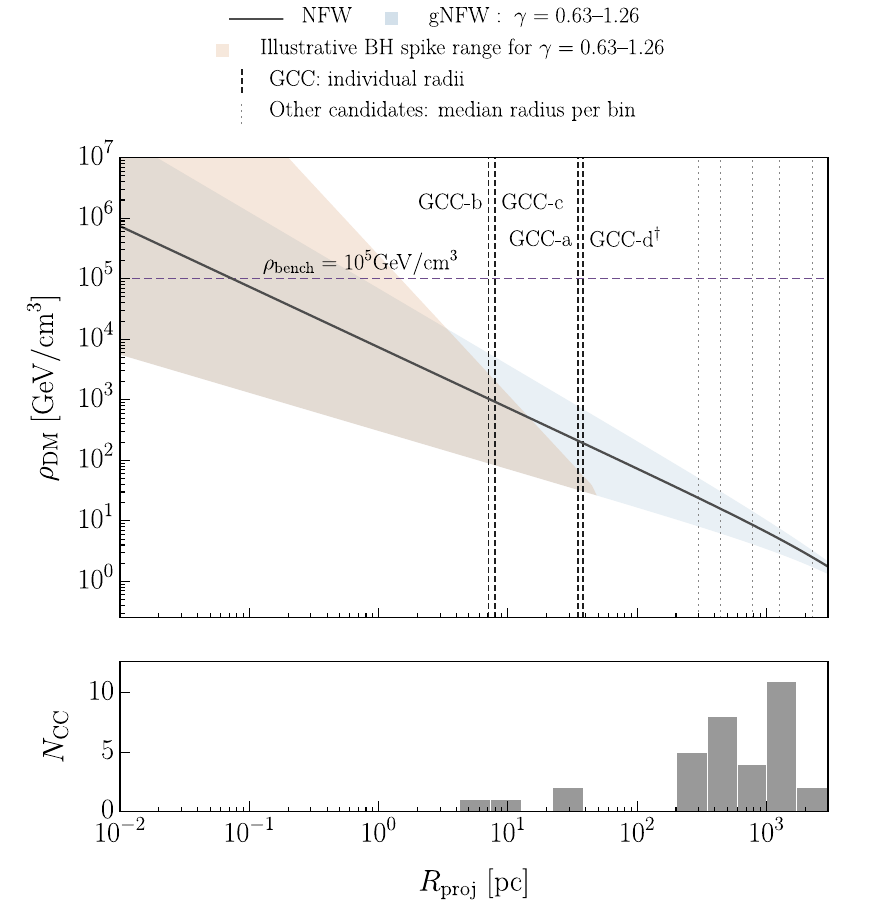}
    \caption{Reference DM density profiles and projected positions of classical Cepheids toward the Galactic center. The reference NFW curve has $\gamma=1$, $\rho_s=0.464\,\mathrm{GeV/cm^3}$, and $r_s=16.25\,\mathrm{kpc}$ in Eq.~\eqref{eq:NFW}. The blue-shaded region illustrates gNFW profiles with $0.63\leq\gamma\leq1.26$, holding $r_s$ and the local density $\rho_\odot\simeq0.4\,\mathrm{GeV/cm^3}$ fixed. The orange shading shows the BH-spike profiles, continuously matched to the corresponding gNFW profiles at $R_{\rm sp}$, with $\gamma_{\rm sp}=(9-2\gamma)/(4-\gamma)$. For each $\gamma$, we vary $R_{\rm sp}$ over the adopted range up to the conditional 95\% upper limit from the S2+S38+S55 analysis in Table~B1 of Ref.~\cite{Shen:2023kkm}. We adopt a Sun--Galactic center distance $R_0=8.275\,\mathrm{kpc}$. Dark vertical lines mark the individual projected positions of the four nuclear stellar disk Cepheids~\cite{matsunaga2011three,matsunaga2015kinematics}. GCC-d is retained as a candidate with uncertain classification. Light vertical lines indicate the median projected radii of the binned sample compiled from the selected catalogs and distance studies~\cite{chen2018extinction,skowron2019map,dekany2019darkness,skowron2025distances,wang2025milky}. The lower panel shows the numbers of objects in the selected catalog sample per projected-radius bin. The density curves are evaluated at $r=R_{\rm proj}$ and therefore give upper estimates at the stellar positions within each assumed spherical profile. The horizontal dashed line marks the simulation benchmark $\rho_{\rm DM}=10^5\,\mathrm{GeV/cm^3}$.}
    \label{fig:GC_cepheids}
\end{figure}

The Galactic center is a natural candidate for this search because the DM density may increase substantially toward the center. To compare this possibility with the locations of observed pulsating stars, we adopt a generalized Navarro--Frenk--White (gNFW) profile~\cite{Zhao:1995cp},
\begin{equation}
\rho(r)=\frac{\rho_s}{(r/r_s)^\gamma\left(1+r/r_s\right)^{3-\gamma}},
\label{eq:NFW}
\end{equation}
where $r$ is the Galactocentric radius, $\rho_s$ is the density normalization, $r_s$ is the scale radius, and $\gamma$ determines the inner behavior $\rho\propto r^{-\gamma}$. The standard Navarro--Frenk--White (NFW) profile corresponds to $\gamma=1$~\cite{Navarro:1996gj}.

For the reference NFW profile~\cite{ou2024dark,Feng2025TheRC}, we adopt $\rho_s=0.464\,\mathrm{GeV/cm^3}$ and $r_s=16.25\,\mathrm{kpc}$. These illustrative parameters give a local density $\rho_\odot\equiv\rho(R_0)\simeq0.4\,\mathrm{GeV/cm^3}$ at $R_0=8.275\,\mathrm{kpc}$, and an extrapolated density $\rho(1\,\mathrm{pc})\simeq 7.54\times10^3\,\mathrm{GeV/cm^3}$. For the gNFW comparison, we vary $\gamma$ while holding $r_s$ and $\rho_\odot$ fixed, adjusting $\rho_s$ accordingly.

The extrapolation from Galactic kinematics to parsec scales remains uncertain. An inner slope $\gamma=0.95^{+0.31}_{-0.32}$ is consistent with Galactic kinematic data in a dynamical analysis using a more general halo parameterization~\cite{wang:2022milky}. Motivated by this range, the shaded region in Fig.~\ref{fig:GC_cepheids} shows the variation over $0.63\leq\gamma\leq1.26$ at fixed $r_s$ and $\rho_\odot$. This illustrates the sensitivity to the inner slope and does not represent the full posterior uncertainty of that analysis. Baryonic contraction can further increase the central density, although the resulting profile need not retain the gNFW form~\cite{cautun:2020milky}.

The growth of the central supermassive black hole can modify the dark matter distribution in the inner Galaxy. The slope of the resulting spike is given by \mbox{$\gamma_{\rm sp}=(9-2\gamma)/(4-\gamma)$} in the idealized adiabatic limit~\cite{Gondolo:1999ef}. For each $\gamma$ shown in Fig.~\ref{fig:GC_cepheids}, we vary the spike radius $R_{\rm sp}$ and match the spike continuously to the corresponding gNFW profile in Eq.~\eqref{eq:NFW} at $R_{\rm sp}$,
\begin{equation}
    \rho_{\rm sp}(r;\gamma,R_{\rm sp}) =
    \begin{cases}
        \rho_{\rm gNFW}(R_{\rm sp};\gamma)
        \left(r/R_{\rm sp}\right)^{-\gamma_{\rm sp}},
        & r < R_{\rm sp}, \\
        \rho_{\rm gNFW}(r;\gamma),
        & r \ge R_{\rm sp}.
    \end{cases}
    \label{eq:gc_spike}
\end{equation}
The reference NFW case, $\gamma=1$, gives $\gamma_{\rm sp}=7/3$.

The spike radius and slope depend on the black hole formation history and subsequent dynamical evolution~\cite{Ullio:2001fb,Bertone:2024wbn}. The idealized adiabatic prescription gives $R_{\rm sp}\simeq19\,\mathrm{pc}$ for the reference NFW parameters and a black hole mass of $4\times10^6\,M_\odot$, but this prediction is subject to stellar-orbit constraints~\cite{Lacroix:2018zmg,Shen:2023kkm}. In particular, updated S2 data disfavor the unmodified adiabatic spike predicted from an initial NFW cusp under the assumptions of Ref.~\cite{Shen:2023kkm}. The spike curves in Fig.~\ref{fig:GC_cepheids} are thus illustrative profiles whose observational viability depends on their adopted parameters.

Four classical Cepheids have been identified near the Galactic center and studied through photometric and spectroscopic observations, with their kinematics supporting membership in the nuclear stellar disk~\cite{matsunaga2011three,matsunaga2013cepheids,matsunaga2015kinematics}. Figure~\ref{fig:GC_cepheids} compares their projected separations from Sgr~A$^*$, together with those of a larger selected Cepheid sample, with the adopted DM profiles. For a spherical profile that decreases with radius, the true Galactocentric distance satisfies $r\geq R_{\rm proj}$, so $\rho(r)\leq\rho(R_{\rm proj})$. Evaluating the profile at a projected position therefore gives an upper estimate of the density experienced by that star within the assumed model. For the four nuclear stellar disk Cepheids, the reference NFW profile gives densities of order $10^2$--$10^3\,\mathrm{GeV/cm^3}$, below the simulation benchmark of $10^5\,\mathrm{GeV/cm^3}$. A spike can increase these estimates if the stars lie within $R_{\rm sp}$, with the largest enhancement occurring well inside its outer boundary.

These comparisons quantify the DM exposure of currently known targets and identify where additional discoveries could be most useful. Pulsating stars found closer to a surviving central DM concentration could experience substantially stronger heating. Extinction, crowding, and uncertainties in the extinction law affect the identification and distance estimates of stars toward the inner Galaxy~\cite{matsunaga2016lack,chen2018extinction}, so the observed distribution does not exhaust the possible targets. The Galactic center also hosts a large population of Mira variables~\cite{Matsunaga2009ANS}, whose extended envelopes provide additional motivation for this environment, as discussed in Sec.~\ref{sec:mira}.

\subsection{$\omega$ Centauri and other compact stellar systems}
\label{sec:env:omegacen}

\begin{figure}[!t]
    \centering
    \includegraphics[width=0.9\linewidth]{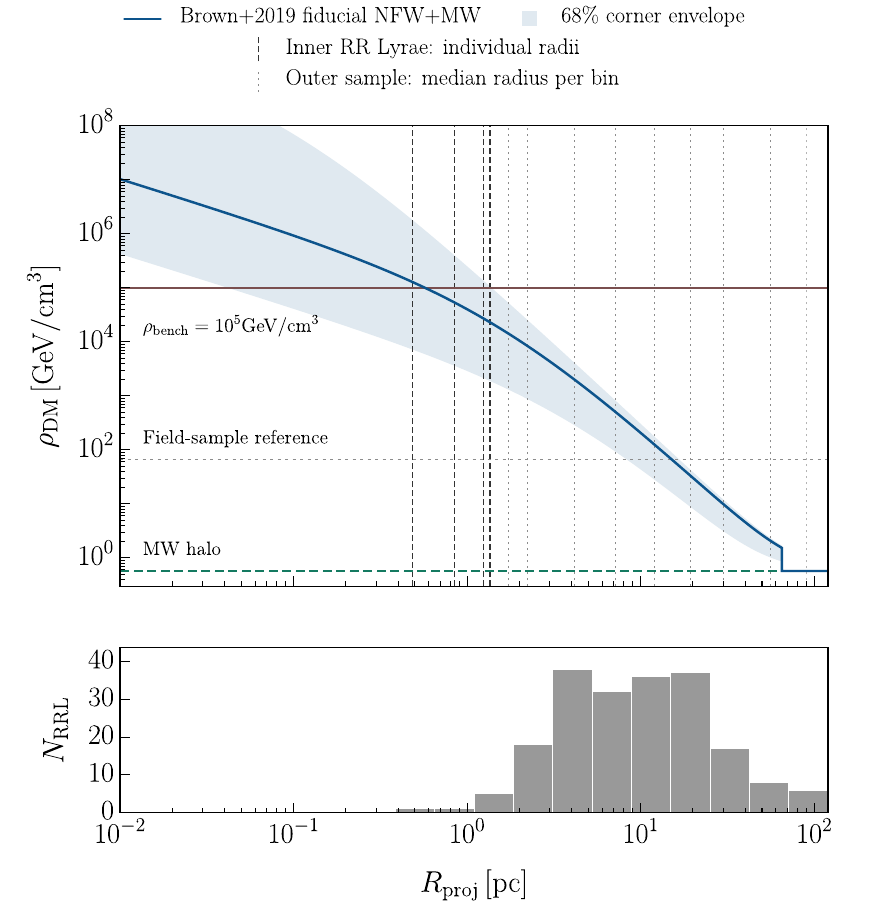}
    \caption{Illustrative DM density profiles and the projected distribution of RR Lyrae candidates toward $\omega$ Centauri. The reference NFW profile adopts $r_s=1.63\,\mathrm{pc}$ and $M_{\rm DM}=10^{5.4}\,M_\odot$ within the truncation radius $r_t=65\,\mathrm{pc}$~\cite{Brown:2019whs}, together with a smooth Milky Way contribution of $0.57\,\mathrm{GeV/cm^3}$. The shaded region is bounded by profiles constructed from opposite corners of the quoted marginal 68\% parameter intervals and should not be interpreted as a density credible band. Dark vertical lines mark individual projected radii in the inner sample, while light vertical lines mark bin medians in the outer sample. The lower panel shows the projected-radius distribution of the 199 cataloged RR Lyrae candidates~\cite{braga2016rr}. The projected radii are calculated using the cluster center $(201.697,-47.47949)$ and distance $5.43\,\rm kpc$ adopted from the 2010 version of Harris catalog~\cite{Harris2010ANC}. Horizontal lines indicate the $10^5\,\mathrm{GeV/cm^3}$ benchmark, the field-sample reference of $66\,\mathrm{GeV/cm^3}$, and the smooth Milky Way contribution.}
    \label{fig:omegacen}
\end{figure}

$\omega$ Centauri is a massive Galactic globular cluster located about $5\,\mathrm{kpc}$ from the Sun. Globular clusters generally show little evidence for substantial bound DM, but $\omega$ Centauri may be an exception because of its proposed origin as the remnant nucleus of a disrupted dwarf galaxy, which could have retained part of its original DM halo~\cite{Bekki:2003qw,Pfeffer_2021}. Dynamical models allow a centrally concentrated DM component~\cite{Brown:2019whs,Evans:2021bsh}, making it a candidate environment in which pulsating stars could experience enhanced DM heating. The nature of the inferred non-luminous mass nevertheless remains uncertain, with an intermediate-mass black hole~\cite{Noyola:2008kt,haberle:2024fast} and a concentration of stellar remnants~\cite{Banares-Hernandez:2015kft} providing alternative interpretations of the central kinematics.

The pulsating stars available for this search in $\omega$ Centauri are RR Lyrae stars and type II Cepheids. Classical Cepheids are not expected in its old stellar population because the intermediate-mass stars that produce them have long since evolved beyond the Cepheid phase~\cite{Catelan:2015}. RR Lyrae stars and type II Cepheids instead arise from the evolution of low-mass stars and are characteristic of old stellar populations. Extensive optical and near-infrared observations provide well-sampled light curves for nearly 200 RR Lyrae candidates~\cite{braga2016rr,braga2018rr}, while the relatively low foreground extinction facilitates their characterization. These observations allow us to assess known pulsating stars as targets for DM heating under the assumed density profiles.

To assess the possible DM exposure of the observed stars, Fig.~\ref{fig:omegacen} shows an illustrative NFW DM profile based on Ref.~\cite{Brown:2019whs} together with the projected distribution of RR Lyrae candidates around the cluster center. The reference profile gives densities of order $10^5\,\mathrm{GeV/cm^3}$ at the projected positions of the innermost cataloged candidates and reaches approximately $10^6\,\mathrm{GeV/cm^3}$ at $r\simeq0.1\,\mathrm{pc}$, closer to the center than the displayed sample. As discussed in Sec.~\ref{sec:env:gc}, evaluating a decreasing spherical profile at projected stellar radii gives upper density estimates for cluster members. These comparisons motivate using $10^5$ and $10^6\,\mathrm{GeV/cm^3}$ as illustrative environmental benchmarks for our stellar calculations, with their applicability depending on the retained DM distribution and the true stellar positions. Future discoveries closer to the center could provide targets in regions of higher predicted density.

Other compact stellar systems offer related possibilities. M15 hosts RR Lyrae stars and type II Cepheids~\cite{tuairisg2003triffid,bhardwaj2021optical}, although studies of M15 and NGC~6397 illustrate how stellar remnants can account for central non-luminous mass concentrations~\cite{den2014central,Vitral:2022apu}. Elevated dynamical mass-to-light ratios in S999 and compact systems around Centaurus~A~\cite{janz2015elevated,dumont2022population}, together with evidence connecting some compact systems to tidally stripped dwarf galaxies~\cite{wang2023evolutionary}, motivate further searches for retained DM. As in the case of $\omega$ Centauri, their usefulness for this analysis depends on identifying observable pulsating stars in candidate regions of sufficiently enhanced DM density.

\subsection{Possible local enhancement}
\label{sec:env:sub}

Compact DM structures can locally enhance the density above that of the smooth Galactic halo. The extent of such a structure relative to the stellar envelope determines how much of the resonant surface is exposed to the enhanced DM flux. Boson stars provide examples of such concentrations, including axion stars formed within axion miniclusters and dark photon stars arising from inflationary production~\cite{Eggemeier:2019jsu,Gorghetto:2022sue}. Dark photon stars are directly relevant to the DPDM scenario considered here, while axion stars illustrate analogous structures in other bosonic DM models. Bound DM halos around stars provide another possible source of enhanced local density~\cite{Budker:2023sex}. Close encounters between boson stars and ordinary stars, including binary systems containing variable stars, may lead to tidal disruption of the bosonic configurations. The resulting DM debris could form localized overdensities or tidal streams, potentially enhancing the DM density near variable stars relative to the ambient Galactic value. Encounters between a pulsating star and a compact DM concentration could produce transient heating. The resulting signal would depend on the encounter duration relative to the thermal and pulsation response times, and its prediction requires a dedicated treatment of the evolving DM exposure.

In the inner Galaxy, dynamical constraints on a local DM enhancement depend on its spatial extent. Dynamical observations indicate that the Galactic nuclear star cluster contains an extended mass distribution of order $10^7M_\odot$ within the central $\mathcal{O}(10)\,\rm{pc}$, in addition to the central supermassive black hole~\cite{Fritz:2014,feldmeier2025spectroscopic}. For illustration, an enclosed mass of $2\times10^7M_\odot$ within $10\,\rm{pc}$ corresponds to a mean density of approximately $1.8\times10^5\gcc$. However, this mass is predominantly associated with the stellar population and cannot be directly attributed to non-baryonic DM. Although dynamical observations constrain the total enclosed mass, they do not uniquely determine the local DM density without additional assumptions about its spatial distribution. Consequently, localized DM overdensities may remain possible on sufficiently small scales, subject to constraints from stellar kinematics and the enclosed mass profile. As an illustrative benchmark, a mean DM density of $\rhodm=10^7\gcc$ within $0.1\,\mathrm{pc}$ of the Galactic center corresponds to an enclosed DM mass of about $10^3\,M_\odot$.

\section{Stellar models and numerical methods}
\label{sec:sim}

\subsection{Reference stellar models}
\label{sec:sim:models}

We use Modules for Experiments in Stellar Astrophysics (MESA)~\cite{paxton2011modules,paxton2013modules,paxton2015modules,Paxton:2017eie,paxton2019modules,MESA:2022zpy}, version r25.12.1, to follow the response of pulsating stars to dark photon energy exchange. The time-dependent convection (TDC) treatment adopted in Ref.~\cite{farag2026self} allows an evolutionary model to develop nonlinear pulsations while retaining its interior structure and composition profile. The numerical calculations were performed using MESA version r25.12.1, in which the TDC implementation was available as a development feature. Although TDC has been further integrated into subsequent MESA releases, we have verified that the newer implementation reproduces our numerical results. It includes turbulent convection and eddy viscosity, and has been shown to reproduce periods and light-curve morphologies obtained with \texttt{MESA-RSP}~\cite{farag2026self}.

For each stellar class, we evolve a model through the instability strip without dark photon effects and follow its pulsation into a reference limit cycle. The three benchmark models in Table~\ref{tab:bench} are adapted from Ref.~\cite{farag2026self} and the example configurations distributed with MESA. Detailed configurations for each benchmark stellar model are provided in our repository \url{https://github.com/Jaeyoung0629/Cepheid_with_DP}.

\begin{table}[t]
    \centering
    \renewcommand{\arraystretch}{1.25}
    \begin{tabular}{lccccc}
        \hline
        Class & $M/\Msun$ & $L/\Lsun$ & $R/\Rsun$ & $T_{\rm eff}\,[\mathrm{K}]$ & $\Pi\,[\mathrm{d}]$ \\
        \hline
        Classical Cepheid & 6 & 5060 & 78.95 & 5615 & 11.89 \\
        RR Lyrae & 0.62 & 71.29 & 6.990 & 6438 & 0.8694 \\
        Type II Cepheid (BL Her-like) & 0.52 & 255.2 & 17.82 & 5888 & 4.473 \\
        \hline
    \end{tabular}
    \caption{Reference stellar models used in the nonlinear pulsation calculations. The luminosity $L$, radius $R$, effective temperature $T_{\rm eff}$, and pulsation period $\Pi$ are averages over the last 10 reference pulsation cycles computed without dark photon effects.}
    \label{tab:bench}
\end{table}

\subsection{Energy exchange and measured observables}
\label{sec:sim:source}

We include resonant absorption and dark photon emission through the \texttt{other\_energy} hook in MESA. At every timestep, we locate the resonance $\omega_p(r)=\mdp$, evaluate the radial conversion depth $\tau_0$ from Eq.~\eqref{eq:tau} with $v_r=\vdm$, and compute $L_{\rm DM}$ using Eq.~\eqref{eq:LDMfull}. The net contribution of dark photons to the specific energy generation rate in cell $i$ is
\begin{equation}
\epsilon_{{\rm DP},i}(t)=\frac{L_{\rm DM}(t)}{\Delta m_i(t)}\,\delta_{i,i_{\rm res}}-\epsilon_{{\rm cool},i}(t),
\label{eq:source_cell}
\end{equation}
where $i_{\rm res}$ denotes the cell whose electron density is closest to $n_e^{\rm res}$, $\delta_{i,i_{\rm res}}$ is the Kronecker delta, and $\epsilon_{{\rm cool},i}$ is the specific cooling rate $Q_{{\rm cool},i}/\rho_{\star,i}$ evaluated in cell $i$ as described in Sec.~\ref{sec:absorption:cooling}. Here $\Delta m_i$ is the mass of the $i$-th cell, rather than its enclosed mass coordinate. This assignment preserves the instantaneous total deposited power as the resonance moves through the mesh. Dark photon emission is incorporated as a local cooling term, with the emissivity evaluated using the rightmost expression in Eq.~\eqref{eq:cool} and integrated over the volume of each numerical cell. Thus, our calculations simultaneously account for resonant heating from dark photon DM conversion and energy losses due to dark photon emission. The same expression for the net energy source is applied to every numerical grid cell, including those where resonant heating vanishes and only dark photon cooling contributes.

Each target calculation starts from the same reference model for its stellar class, after which absorption and emission are introduced together for pulsation. The procedure measures the response of an initially identical stellar structure to dark photon energy exchange. After introducing these terms, we discard the first 190 pulsation cycles to eliminate transient behavior and evaluate the observables over the subsequent 10 cycles. The reported observables are averaged over these 10 cycles. By this stage, the relative change in pulsation amplitude between successive cycles is smaller than $10^{-4}$, indicating that the pulsation has approached a stable limit cycle.

To isolate the pulsation response to dark photon absorption and emission for a given initial stellar structure, we neglect dark photon effects during the preceding stellar evolution. To assess the validity of using the reference evolutionary background computed without dark photon effects, we performed additional cooling-only evolution tests for dark photon masses $\mdp=0.1$, $1$, and $10\,\mathrm{meV}$, varying the kinetic mixing parameter $\eps$ while keeping the product $\eps\mdp$ fixed. We find that models with the same $\eps\mdp$ exhibit broadly consistent evolutionary responses across the tested mass range. For $\eps\mdp\lesssim 10^{-11}\,\mathrm{eV}$, the deviations in the terminal effective temperature, luminosity, and radius remain sub-percent level. At $\eps\mdp=3.16\times10^{-11}\,\mathrm{eV}$, these deviations increase to approximately $0.5\%$, $4$--$5\%$, and $3\%$, respectively, and become as large as $3.5\%$, $45\%$, and $30\%$ at $\eps\mdp=10^{-10}\,\mathrm{eV}$. These results indicate that sufficiently strong dark photon cooling significantly modifies the stellar evolutionary background, such that pulsation predictions based on the reference models evolved without dark photon effects cannot be reliably extrapolated into this regime without accounting for the modified stellar evolution.

We measure the mean radius, pulsation period, mean luminosity, and luminosity amplitude. The amplitude of each cycle is defined as $L_{\rm pp}=L_{\max}-L_{\min}$ before averaging over the retained cycles. For each observable $X$, we report the fractional deviation $\Delta X/X_0=(X-X_0)/X_0$, where $X$ and $X_0$ denote the values averaged over the retained pulsation cycles in the target and reference runs, respectively.
All luminosities and luminosity amplitudes in these calculations are bolometric.

For each run, we estimate the uncertainty in the mean of each observable using the standard error of the mean (SEM), calculated from the cycle-by-cycle measurements. The uncertainty in $\Delta X/X_0$ is then obtained through first-order error propagation, combining the SEM contributions from the target and reference runs in quadrature under the assumption of negligible covariance. These uncertainties provide an estimate of the variability of the cycle-averaged observables under the assumption of independent cycle-to-cycle fluctuations and do not account for systematic uncertainties associated with stellar-model assumptions, residual convergence errors, or numerical resolution.

\section{Results}
\label{sec:results}

The nonlinear pulsation calculations in Secs.~\ref{sec:results:cc} and~\ref{sec:results:compare} use $\rhodm=10^5\,\mathrm{GeV/cm^3}$ and a single incident speed $\vdm=100\,\mathrm{km/s}$ and neglect gravitational focusing. We first use the classical Cepheid benchmark to identify the dependence on resonance location and kinetic mixing, then compare its response with those of the RR Lyrae and type II Cepheid benchmarks. This comparison connects the calculation to the old stellar populations discussed in Sec.~\ref{sec:env:omegacen}. Section~\ref{sec:results:reach} presents illustrative statistical estimates and particle parameter projections, with the assumptions of each estimate specified separately.

\subsection{Classical Cepheids}
\label{sec:results:cc}

\begin{figure}[t]
    \centering
    \includegraphics[width=0.85\linewidth]{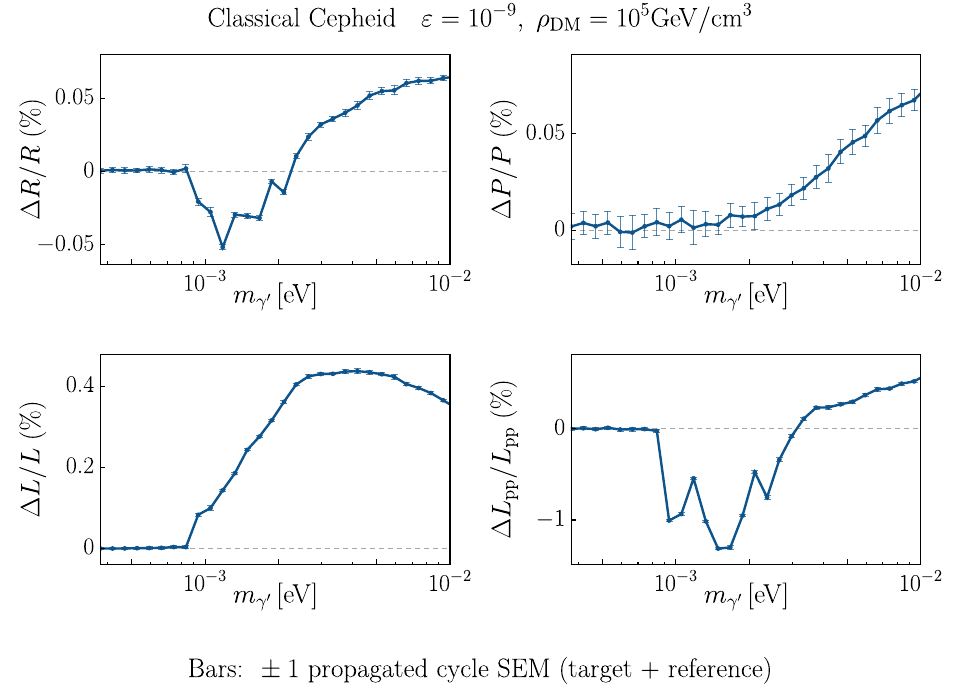}
    \caption{Fractional changes in the mean radius, period, mean luminosity, and luminosity amplitude of the classical Cepheid benchmark in Table~\ref{tab:bench}, as functions of the dark photon mass. The calculations use $\eps=10^{-9}$, $\rhodm=10^5\,\mathrm{GeV/cm^3}$, and $\vdm=100\,\mathrm{km/s}$ without gravitational focusing. Error bars show uncertainties propagated from the standard errors of the mean (SEMs) of the target and reference runs, estimated from the retained pulsation cycles in each run.}
    \label{fig:ccbench}
\end{figure}

Figure~\ref{fig:ccbench} shows that the luminosity amplitude responds at the percent level, while the period and mean radius change by less than $10^{-3}$. These small structural changes are consistent with the weak period response expected from the period--mean-density relation in Appendix~\ref{app:pulsation}. The mean luminosity increases by up to approximately $0.5\%$.

The increase in mean luminosity can be understood in terms of the deposited power. If the envelope has thermally relaxed and changes in other energy sources and losses are negligible, the additional surface luminosity is approximately the cycle-averaged absorbed power. The numerical responses broadly follow this estimate over the sampled configurations shown in Fig.~\ref{fig:meanL_comparison} in Appendix~\ref{app:mean_luminosity}.

For $\eps=10^{-9}$, the amplitude changes little for $\mdp\lesssim0.8\,\mathrm{meV}$, decreases around $\mdp\simeq1$--$3\,\mathrm{meV}$, and increases by up to approximately $0.5\%$ at larger masses. This pattern can be interpreted through the changing resonance location relative to the He II driving region. As discussed in Sec.~\ref{sec:sim:why}, additional heating can modify the mean envelope structure and the phase-dependent exchange of energy with the pulsation. Unequal shifts in the maximum and minimum luminosities allow the mean luminosity to increase while the pulsation amplitude decreases. Their separate contributions to the amplitude change are shown in Fig.~\ref{fig:pp_min_max} in Appendix~\ref{sec:supp}.

A possible explanation for the amplitude enhancement at larger masses is that the resonance occurs below the He II opacity bump, allowing deposited energy to be retained during compression and increase the luminosity maximum. The amplitude increases if this rise exceeds the change in the luminosity minimum.

In this benchmark envelope, increasing the dark photon mass shifts the resonance from the outer layers, where thermal readjustment timescales are relatively short, to deeper layers with longer thermal response times, as illustrated in Fig.~\ref{fig:thermal_time} in Appendix~\ref{app:thermal_response}. These timescales help explain the mass dependence of the pulsational response, although the sign of the amplitude change is determined by the overall balance between driving and damping. When the resonance occurs near the opacity bump, the deposited energy can modify the local ionization and opacity profiles. As Fig.~\ref{fig:pp_min_max} shows, the amplitude can decrease even when the maximum luminosity increases, provided that the minimum luminosity increases by more.

\begin{figure}[t]
    \centering
    \includegraphics[width=0.8\linewidth]{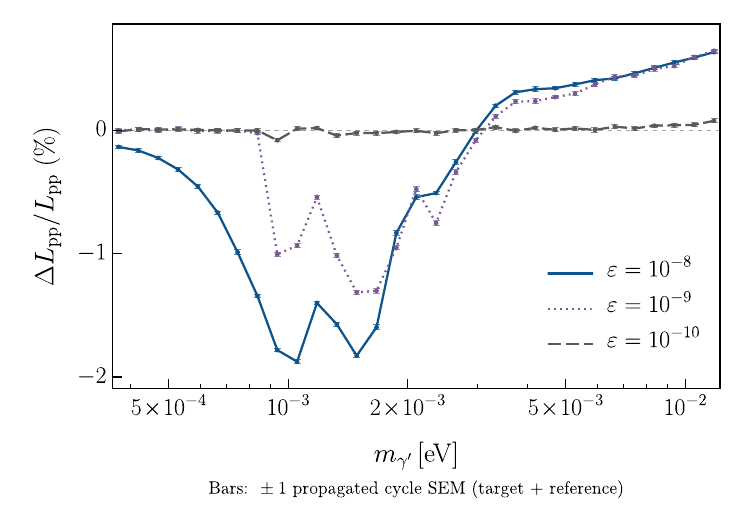}
    \caption{Fractional change in the luminosity amplitude of the classical Cepheid benchmark for $10^{-10}\leq\eps\leq10^{-8}$, at $\rhodm=10^5\,\mathrm{GeV/cm^3}$ and $\vdm=100\,\mathrm{km/s}$ without gravitational focusing. The convergence of several curves at larger mixing illustrates an approximately saturated response over the displayed parameter range. Error bars are propagated from the standard errors of the mean (SEMs) of the target and reference runs.}
    \label{fig:eps}
\end{figure}

The mixing scan in Fig.~\ref{fig:eps} covers $10^{-10}\leq\eps\leq10^{-8}$ and tests the approach to saturated absorption. Increasing $\eps$ initially increases the absorbed power, but the conversion probability approaches unity at sufficiently large conversion depth. Several of the larger-mixing curves then approach a common amplitude response over part of the mass range, consistent with the geometric power limit in Eq.~\eqref{eq:Lgeo}. Across the displayed mixing values, the largest amplitude suppression is approximately $2\%$, obtained for $\eps=10^{-8}$. For comparison, the solar global fit $\eps\mdp\lesssim1.8\times10^{-12}\,\mathrm{eV}$~\cite{Vinyoles:2015aba} restricts $\eps=10^{-9}$ to $\mdp\lesssim1.8\,\mathrm{meV}$. For $\eps=10^{-9}$, the suppression in Fig.~\ref{fig:ccbench} between $1$ and $1.8\,\mathrm{meV}$ is consistent with the solar global fit. The XENON1T bound on solar dark photons~\cite{An:2020bxd} restricts this interval to masses below about $1.45\,\mathrm{meV}$, as shown in Fig.~\ref{fig:reach}. At larger masses, smaller mixing is required to satisfy both bounds. We include the $\eps=10^{-8}$ curve to illustrate the approach to saturation, although it exceeds both bounds throughout the displayed mass range. The mixing required to approach this regime depends on both the dark photon mass and the density gradient at the resonance. Emission continues to increase with $\eps^2$ at fixed stellar conditions, so saturation of absorption alone does not imply a mixing-independent stellar response at arbitrarily large $\eps$.

\subsection{RR Lyrae stars and type II Cepheids}
\label{sec:results:compare}

\begin{figure}[t]
    \centering
    \includegraphics[width=\linewidth]{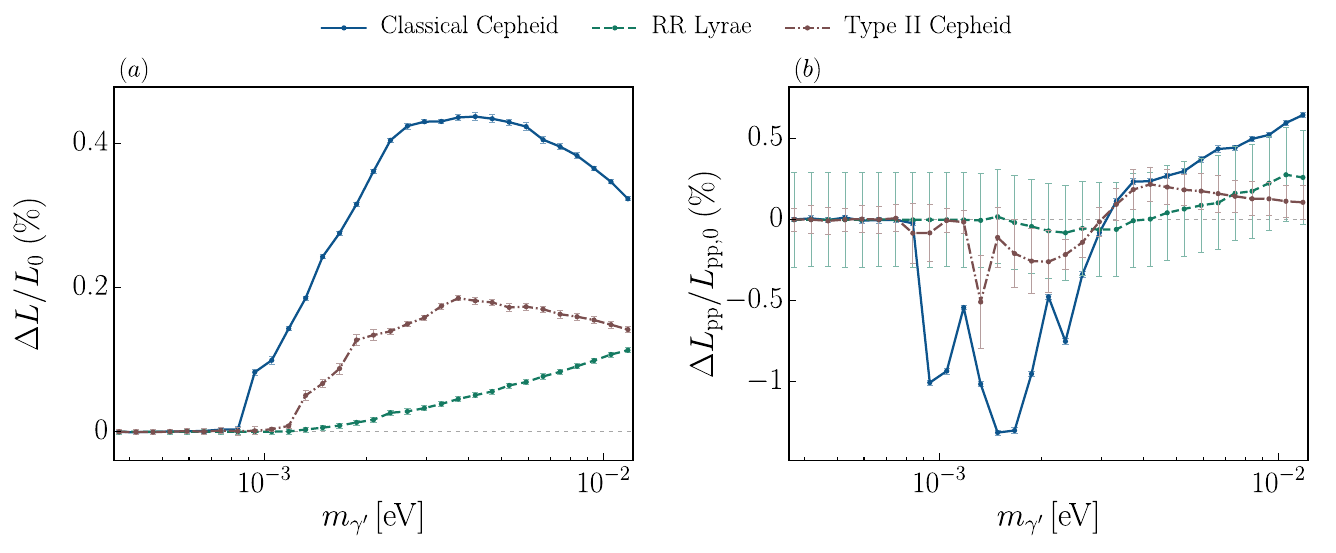}
    \caption{Comparison of the fractional changes in mean luminosity and luminosity amplitude for the three reference models at $\eps=10^{-9}$, $\rhodm=10^5\,\mathrm{GeV/cm^3}$, and $\vdm=100\,\mathrm{km/s}$ without gravitational focusing. Each response is normalized to the corresponding model computed without dark photon effects.}
    \label{fig:class_comparison}
\end{figure}

The RR Lyrae and type II Cepheid benchmarks extend the calculation to variables found in old stellar populations. Figure~\ref{fig:class_comparison} compares their mean luminosity and amplitude responses with those of the classical Cepheid at common DM parameters. The full responses of all four observables are shown in Figs.~\ref{fig:rrl} and~\ref{fig:t2c} in Appendix~\ref{sec:supp}.

\subsubsection{RR Lyrae stars}
\label{sec:results:rrl}

RR Lyrae stars provide targets in old populations and are driven by partial ionization in their envelopes~\cite{Marconi_2015}. The benchmark in Table~\ref{tab:bench} allows us to examine how the different envelope structure changes the mass dependence of resonant heating. 
At $\eps=10^{-9}$, the mean luminosity increases by approximately $0.1\%$ near $\mdp\simeq10\,\mathrm{meV}$. The peak-to-peak luminosity amplitude changes by less than $0.3\%$, comparable to the propagated cycle-to-cycle uncertainty, so the amplitude response at this mixing is not resolved by the present calculation. Although these dark photon-induced changes are smaller than those obtained for classical Cepheids, RR Lyrae stars may reside in environments with higher DM densities, as illustrated in Fig.~\ref{fig:omegacen}. In particular, a DM density of $\rho_{\rm DM}=10^6\,\mathrm{GeV/cm^3}$ may be realized near the projected positions of the innermost RR Lyrae candidates for some of the DM profiles considered in Fig.~\ref{fig:omegacen}. At this density, the deposited DM power is enhanced by an order of magnitude relative to the benchmark density, potentially leading to correspondingly larger changes in the pulsation observables.

The central values suggest a pattern of suppression followed by enhancement similar to that of the classical Cepheid. At fixed $\mdp$, Eq.~\eqref{eq:neres} selects the same resonant electron density, while its location relative to the driving region depends on the stellar envelope. Comparing the two stars therefore requires their resonance radii, conversion depths, and thermal structures.

\subsubsection{Type II Cepheids}
\label{sec:results:t2c}

For type II Cepheids, we adopt the BL Her-like benchmark listed in Table~\ref{tab:bench}. Type II Cepheids comprise several subclasses, including BL Her, W Vir, and RV Tau stars, of which BL Her stars have the shortest pulsation periods, typically $1$--$4~\mathrm{days}$. Our benchmark is chosen to be representative of this short-period subclass and to have properties comparable to those of type II Cepheids observed in $\omega$ Centauri. Nonlinear pulsation models of type II Cepheids and detailed theoretical studies of BL Her stars provide the basis for this choice~\cite{Smolec_2016,Das_2021}. The benchmark therefore probes the response of short-period type II Cepheids but does not necessarily represent that of the longer-period W Vir and RV Tau subclasses.

The mean luminosity changes by at most approximately $0.2\%$, and the amplitude changes by less than approximately $0.5\%$. These responses are similar to those of the RR Lyrae benchmark. Their interpretation depends on the fractional absorbed power and its coupling to the driving region, including the density gradient that enters the conversion depth. The relative responses reported here apply to these benchmark structures. The geometric and structural factors that can favor other variables are discussed in Sec.~\ref{sec:mira}.

\subsection{Projected sensitivity}
\label{sec:results:reach}
\label{sec:prospects:reach}

We use two complementary estimates to connect the numerical stellar responses to observations. A statistical calculation relates a specified residual shift to the required sample size, while absorbed-power estimates based on fixed stellar profiles identify particle parameters that exceed an illustrative luminosity-response threshold. The sample size estimate uses amplitude residuals, while the projection in the dark photon parameter space uses an estimated fractional change in mean luminosity.

\subsubsection{Statistical reach}
\label{sec:prospects:stats}

Comparisons between stars in different DM environments provide a complementary way to reduce dependence on an individual prediction. For luminosity, the relevant observable is a residual from a calibrated period--luminosity relation with the color and composition dependence appropriate to the stellar class. A star whose period changes little can acquire such a residual if its mean luminosity is shifted by an additional envelope heat source absent from the calibration. For amplitude, the reference can be a model matched to the observed period, luminosity, effective temperature, and composition, or an empirical period--amplitude relation. The bolometric luminosities and amplitudes calculated here must be translated to the observed photometric bands using the temperature variation, bolometric corrections, and extinction treatment.

As an illustrative statistical model, let the logarithmic residuals of a reference sample containing $M$ stars follow $\mathcal{N}(0,\sigma^2)$, while those of a target sample containing $N$ stars follow $\mathcal{N}(\mu,\sigma^2)$. Here $\mu$ is the common shift in the mean residual induced by DM heating, and $\sigma$ includes intrinsic and measurement scatter. Each stellar class requires its own calibrated reference relation and uncertainty. In particular, the uncertainty in amplitude predictions need not track that in periods or mean luminosities, because amplitudes depend sensitively on the convection treatment. We consequently retain $\sigma$ as a free parameter in this illustrative comparison. For independent residuals, the median expected significance of the difference of sample means is
\begin{equation}
    Z_\text{sig}^2=\frac{\mu^2}{\sigma^2(1/N+1/M)},
    \qquad
    N=\left[\frac{\mu^2}{Z_\text{sig}^2\sigma^2}-\frac{1}{M}\right]^{-1},
    \label{eq:Z}
\end{equation}
as derived in Appendix~\ref{app:stats}, using an expected-significance construction in the spirit of Ref.~\cite{Cowan:2010js}. The expression for $N$ requires a positive denominator, since a finite reference sample sets a sensitivity floor even if the target sample is made arbitrarily large.

For an illustrative amplitude shift of $|\mu|=0.008\,\mathrm{dex}$ (about $1.8\%$) and $Z_{\rm sig}=2$, a large reference sample gives a required target sample of 100 stars at $\sigma=0.04\,\mathrm{dex}$ or seven at $\sigma=0.01\,\mathrm{dex}$. This shift is comparable in magnitude to the largest suppression in Fig.~\ref{fig:eps}, obtained for $\eps=10^{-8}$, which exceeds the solar bounds. For comparison, a suppression of approximately $1\%$ is obtained near $\mdp\simeq1\,\mathrm{meV}$ for $\eps=10^{-9}$, consistent with both solar bounds. Assuming a common suppression of $1\%$ gives $|\mu|=|\log_{10}(0.99)|\simeq0.00436\,\mathrm{dex}$ and requires 336 or 21 target stars, respectively. Figure~\ref{fig:Nsize} in Appendix~\ref{app:stats} illustrates the dependence on scatter and reference sample size. These estimates assume that the stars share a common response and that the residuals are independent. When the median expected significance equals the threshold, the probability of exceeding it is $50\%$. A higher probability requires a larger sample. Correlated calibration errors and uncertainties in the stellar predictions must be treated separately.

In the classical Cepheid benchmark with $\eps=10^{-9}$, the amplitude change takes both signs as the dark photon mass varies, whereas the mean luminosity generally increases. Consequently, a joint analysis of luminosity and amplitude residuals could provide stronger constraints by exploiting their complementary mass dependence. However, such an analysis requires a more comprehensive statistical treatment, including the correlations between the two observables, and is beyond the scope of this work.

Independent stellar classes can be combined using their predicted shifts and calibrated residual scatters. Appendix~\ref{app:stats} gives the combined significance for this case, including the assumptions about the class fractions in the target and reference samples.

\subsubsection{Particle parameter reach}
\label{sec:results:particle_reach}
\label{sec:compare}

To illustrate the particle parameter range associated with a luminosity response, we evaluate the absorbed power using reference stellar profiles and apply the criterion
\begin{equation}
    \frac{\Delta L_{\rm est}}{L_0}
    \simeq\frac{L_{\rm DM}}{L_0}\geq0.01,
    \label{eq:reach_criterion}
\end{equation}
where $\Delta L_{\rm est}$ is the estimated increase in the mean surface luminosity and $L_0$ is the reference mean luminosity. The estimate uses the absorbed power alone, neglecting dark photon emission and changes to the adopted stellar profile. It assumes that the absorbed power emerges as an additional surface luminosity and that changes in other energy sources and losses are negligible. The illustrative $1\%$ threshold lies below the scatter of individual Milky Way Cepheids about the $W1$ period--luminosity relation~\cite{skowron2025distances}, motivating statistical comparisons of stellar populations. Converting it into an observational sensitivity requires the scatter, calibration uncertainty, and sample size appropriate to the selected stars.

\begin{figure}[t]
    \centering
    \includegraphics[width=0.8\linewidth]{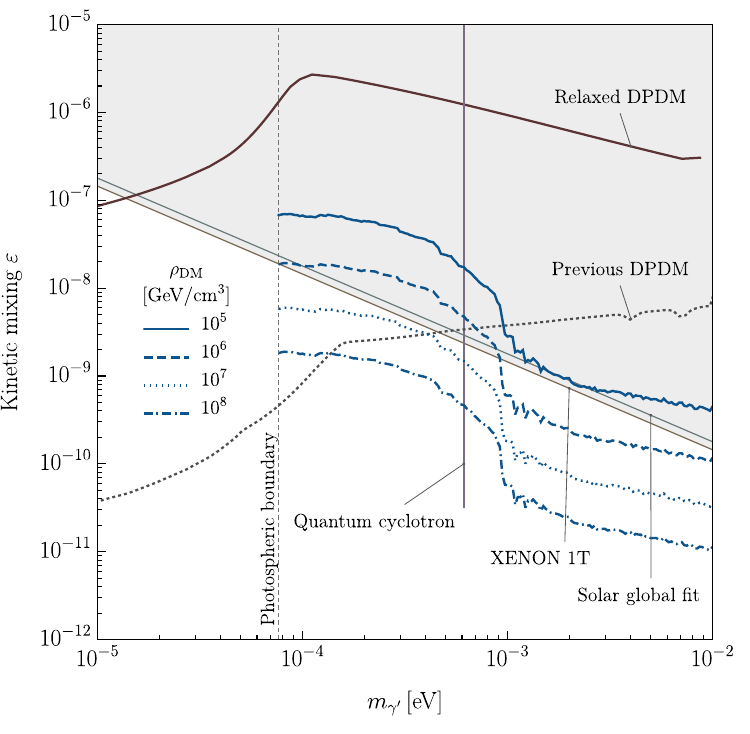}
    \caption{Illustrative mean luminosity response thresholds for classical Cepheids at several DM densities, using Eq.~\eqref{eq:reach_criterion}. The estimates include gravitational focusing and neglect dark photon emission and changes to the adopted stellar profile. Existing bounds include the solar global fit~\cite{Vinyoles:2015aba}, XENON1T solar dark photon searches~\cite{An:2020bxd}, the quantum cyclotron search~\cite{Fan_2022_QC}, and the relaxed cosmological bound of Ref.~\cite{Hook:2025pbn}. Existing constraint curves are obtained from Ref.~\cite{OHare_AxionLimits}, with the revised cosmological curve taken from the source files of Ref.~\cite{Hook:2025pbn}. The vertical dashed line marks the maximum photospheric plasma frequency over the sampled saturated pulsation phases. We retain only masses whose resonances lie inside the photosphere in every sampled profile.}
    \label{fig:reach}
\end{figure}

Figure~\ref{fig:reach} shows the estimated response thresholds for the reference classical Cepheid model of Sec.~\ref{sec:results:cc} at $\rhodm=10^5$, $10^6$, $10^7$, and $10^8\,\mathrm{GeV/cm^3}$, together with existing dark photon bounds. The projected curves include gravitational focusing with Eq.~(\ref{eq:fullgf}) and $v_\text{rms}=100\,\rm{km}/\rm{s}$, whereas the nonlinear pulsation calculations in Secs.~\ref{sec:results:cc} and~\ref{sec:results:compare} neglect it.

In Fig.~\ref{fig:reach}, the $10^5\,\mathrm{GeV/cm^3}$ curve falls below the solar global fit over part of the meV range but remains above the XENON1T bound on solar dark photons. At densities of $10^6\,\mathrm{GeV/cm^3}$ and higher, the response threshold can fall below both bounds. The higher densities are conditional environmental benchmarks, whose applicability to an observed star must be evaluated using its position and the assumed DM distribution. The curves specify illustrative response thresholds and do not constitute exclusion limits derived from stellar data.

The existing bounds probe several distinct processes. Solar energy loss and searches for solar dark photons constrain the interaction independently of the ambient DPDM density~\cite{Redondo:2013lna,Vinyoles:2015aba,An:2020bxd}. In the low-mass regime, the solar global fit shown in Fig.~\ref{fig:reach} gives $\eps\mdp\lesssim1.8\times10^{-12}\,\mathrm{eV}$ at $3\sigma$~\cite{Vinyoles:2015aba}. The fit already allowed variations in the volatile and refractory abundances as nuisance parameters. Searches for solar dark photons absorbed in XENON1T provide a complementary constraint~\cite{An:2020bxd}. These bounds depend on the modeling of solar production, with composition and opacity uncertainties entering the solar interpretation.

Direct searches for dark photons in the local halo, including mirror and receiver experiments and the quantum cyclotron, instead depend on the local DPDM abundance~\cite{Knirck:2018ojz,Tomita:2020usq,Fan_2022_QC}. Cosmological conversion bounds also depend on dark photons constituting DM. The cosmological curve shown in Fig.~\ref{fig:reach} incorporates the weakening due to nonlinear plasma dynamics found in Ref.~\cite{Hook:2025pbn}. This revision does not remove the solar production constraints.

\begin{figure}[t]
    \centering
    \par\medskip
    \includegraphics[width=0.8\linewidth]{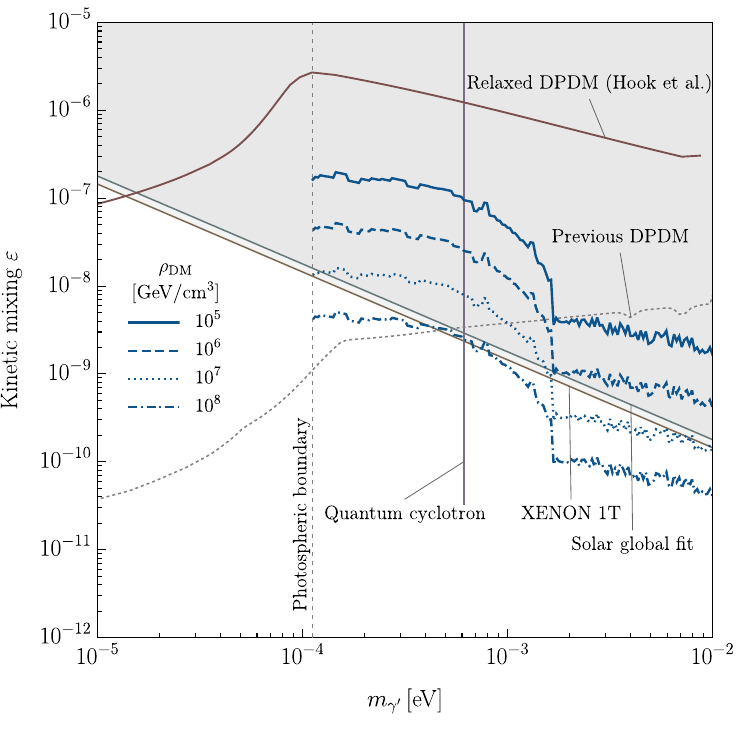}
    \caption{Illustrative mean luminosity response thresholds for RR Lyrae stars at the DM densities indicated in the legend, using Eq.~\eqref{eq:reach_criterion}. The existing bounds are the same as in Fig.~\ref{fig:reach}. The absorbed power is calculated on a single saturated reference cycle computed without dark photon effects, including the effects of gravitational focusing and Maxwellian speed distribution. The luminosity normalization uses the reference cycle mean. The vertical dashed line marks the plasma frequency at the photosphere of the adopted RR Lyrae reference profile. Resonances outside its photosphere are excluded.}
    \label{fig:reach_rrl}
\end{figure}

Fig.~\ref{fig:reach_rrl} shows the corresponding mean luminosity response for the RR Lyrae benchmark, obtained by applying Eq.~\eqref{eq:reach_criterion} to a single reference profile.
Such a projection would be particularly relevant to the targets in $\omega$ Centauri, although their attainable observational precision must be assessed with an RR Lyrae reference relation.

The mean luminosity comparison in Appendix~\ref{app:mean_luminosity} applies to the sampled configurations and does not establish the validity of a heating-only extrapolation where emission substantially modifies the stellar model. At large mixing, cooling can change the structure, evolution, and pulsational stability even after absorption has saturated. A self-consistent sensitivity calculation in that regime requires both energy exchange terms and the corresponding stellar response as mentioned in Sec.~\ref{sec:sim:source}.

\section{Discussion}
\label{sec:discussion}

The pulsation responses and projections in Sec.~\ref{sec:results} identify the stellar signals and precision requirements for a search. Applying them to observations requires connecting the models to individual stars or populations, their possible DM exposure, and an appropriate reference prediction. We discuss observational strategies and astrophysical systematics, the interpretation in models with environmental dependence, and the potential of Mira variables and other DM environments.

\subsection{Observational strategies and systematics}
\label{sec:prospects}

\subsubsection{Environmental comparisons and stellar populations}
\label{sec:prospects:strategy}

The radial variation of the profiles in Fig.~\ref{fig:omegacen} motivates testing whether pulsation residuals correlate with position in $\omega$ Centauri. A common distance reduces one source of uncertainty, but the relation between projected radius and true DM exposure remains conditional on membership, line-of-sight position, and the retained halo. A quantitative analysis should marginalize over the unknown line-of-sight positions using a spatial model for the relevant stellar population and its observational selection. Differential extinction and the radial distributions of the multiple stellar populations also require attention. Differences in metallicity and helium abundance can affect the observables and can correlate with position~\cite{Bellini2009RadialDO,Marino:2011ms,Bellini2017TheSH}. A radial trend must therefore be tested against a stellar population model before being interpreted as DM heating.

The dependence of the amplitude response on resonance location offers an additional diagnostic. At a fixed dark photon mass, stars with different envelope structures can place the resonance in different parts of the driving region and exhibit different responses. Testing this pattern requires models matched to the observed stars. The density dependence of the absorbed power supplies another consistency test, while saturation limits the power available at fixed stellar structure and incident DM flux. Predicting an observable residual requires the stellar profiles, incident velocities, and emission losses in addition to these dependencies.

Composition and environment are also relevant to the use of Cepheids in the distance ladder. Cepheid luminosity calibrations include metallicity corrections that are important when transferring a calibration between stellar populations~\cite{Riess:2021jrx,Ripepi:2022yad,breuval2022improved}. If metallicity and DM environment are correlated in the calibration samples, an additional luminosity shift from DM heating could be partly degenerate with the fitted metallicity dependence. Separating these contributions requires comparisons that control for composition while varying possible DM exposure. The present calculation motivates an independent test of this environmental contribution alongside the composition dependence.

The comparison in Sec.~\ref{sec:compare} assumes the same dark photon mass and kinetic mixing in all environments. Production bounds can change in models with environment-dependent dark sector parameters, including density-dependent effective masses~\cite{DeRocco:2020xdt} and kinetic mixing suppressed in sufficiently dense plasma~\cite{Chakraborty:2020vec}. The outer envelopes of the pulsating stars considered here, with electron densities of order $10^{14}$--$10^{17}\,\mathrm{cm^{-3}}$, probe conditions far more dilute than the solar core. Their possible sensitivity in such models depends on which physical quantity controls the environmental dependence and on its effect on both resonance and coupling.

\subsubsection{Targets and observations}
\label{sec:prospects:surveys}

Extensive optical and near-infrared time series are available for RR Lyrae candidates toward $\omega$ Centauri~\cite{braga2018rr}. The inner candidates are natural priorities for accurate membership assessment, abundance measurements, and light-curve characterization. Their usefulness depends on the retained DM distribution and true stellar positions discussed in Sec.~\ref{sec:env:omegacen}, together with the scatter of a suitable reference relation.

Toward the Galactic center, extinction and stellar crowding complicate the characterization of individual variables. VIRAC2 provides near-infrared time series and astrometry~\cite{smith2025virac2}, GALACTICNUCLEUS provides high angular resolution near-infrared imaging and astrometry~\cite{arranz2025galacticnucleus}, and JWST observations constrain the mid-infrared extinction law~\cite{von2025mid}. Spectroscopy provides access to central Cepheids and the surrounding nuclear stellar population~\cite{matsunaga2013cepheids,feldmeier2025spectroscopic}. Spectroscopic metallicities of inner-disk Cepheids~\cite{matsunaga2023metallicities} and improved infrared distance calibrations~\cite{wang2025milky} further support comparisons across stellar environments.

The known central Cepheids provide individual targets, while larger samples of other variables permit complementary population comparisons. Deeper observations and programs using facilities such as MOONS and Roman offer opportunities to expand and characterize these samples~\cite{MOONSConsortium:2020yeg,Zasowski:2025gki}. A newly identified pulsating star closer to a high-density region could be valuable even without a large accompanying population.

\subsection{Extension to Mira variables}
\label{sec:mira}

The geometric limit on absorbed power motivates investigating stars with a larger resonant area relative to their luminosity. At fixed dark photon mass, mixing, and incident DM parameters, and neglecting gravitational focusing as in Eq.~\eqref{eq:LDMfull}, the fractional heating scales as
\begin{equation}
    \frac{L_{\rm DM}}{L}\propto
    \begin{cases}
        \displaystyle\frac{R_{\rm res}^2}{L\,|\partial\ln n_e/\partial r|_{\rm res}}, & \tau_0\ll1,\\[7pt]
        \displaystyle\frac{R_{\rm res}^2}{L}, & \tau_0\gg1.
    \end{cases}
    \label{eq:class_scaling}
\end{equation}
For a stellar profile, $R_{\rm res}^2/L\propto T_{\rm eff}^{-4}(R_{\rm res}/R)^2$. Cool, extended stars can therefore intercept a larger fractional energy input when the resonance lies sufficiently far out in the envelope. Their density gradients must be evaluated from the individual profiles. Table~\ref{tab:classes} places the reference classes in this broader context.

\begin{table}[t]
    \centering
    \renewcommand{\arraystretch}{1.25}
    \setlength{\tabcolsep}{4pt}
    \footnotesize
    \begin{tabular}{lcccccl}
        \hline
        Class & $L/\Lsun$ & $R/\Rsun$ & $T_{\rm eff}\,[\mathrm{K}]$ & $M/\Msun$ & $\Pi\,[\mathrm{d}]$ & Driving region \\
        \hline
        Classical Cepheid & $10^3$--$10^5$ & $13.6(\Pi/\mathrm{d})^{0.69}$ & 5000--6500 & 3--12 & 1--100 & He II \\
        RR Lyrae & 40--60 & 4--6 & 6000--7500 & 0.6--0.8 & 0.2--1 & He II \\
        Type II Cepheid & $70.5(\Pi/\mathrm{d})^{0.71}$ & $7.0(\Pi/\mathrm{d})^{0.52}$ & 5000--6500 & 0.5--0.6 & 1--50 & He II \\
        Mira & $10^{3.5}$--$10^4$ & 200--500 & 2500--3500 & 1--3 & 100--1000 & H, He I \\
        \hline
    \end{tabular}
    \caption{Illustrative properties of the candidate stellar classes. These approximate ranges are not selection boundaries or the parameters of the specific models in Table~\ref{tab:bench}. The type II Cepheid luminosity and radius relations are from Ref.~\cite{Groenewegen2017t2pl}, and the classical Cepheid radius relation is from Ref.~\cite{bailleul2026surface}. The relevant density gradient depends on the stellar profile, pulsation phase, and dark photon mass.}
    \label{tab:classes}
\end{table}

Mira variables are large-amplitude, long-period pulsating stars on the thermally pulsing asymptotic giant branch~\cite{Catelan:2015}. Their dominant pulsation is generally attributed to the fundamental radial mode~\cite{Wood2015ThePM}, and both the partial ionization of hydrogen and He~I and the interaction between convection and pulsation play important roles in their excitation~\cite{Houdek2015InteractionBC,Xiong2018TurbulentCA}. Their extended envelopes provide large geometric areas for resonant dark photon conversion and may therefore allow substantial energy deposition. Determining the resulting pulsational response, however, requires an appropriate treatment of the extended convective envelope.

Mira variables also offer a large population of potential observational targets. Near-infrared surveys have identified more than a thousand long-period variables toward the Galactic center, including Mira candidates~\cite{Matsunaga2009ANS}, and spectroscopic surveys of the central region have identified luminous evolved stars~\cite{feldmeier2025spectroscopic}. Their infrared brightness allows them to be observed through the strong interstellar extinction toward this region, although their usefulness for the present search depends on their locations within the assumed DM distribution. Mira period--luminosity relations have been studied both in external galaxies and in the Milky Way~\cite{Whitelock:2008au,Sanders:2023jkl,sanders2024epoch}.

With the MESA-TDC setup adopted in this work, we have not obtained a stable nonlinear pulsation limit cycle for a Mira model and therefore cannot directly calculate its response to dark photon heating. Instead, we estimate the deposited power using an illustrative stellar envelope profile computed with MESA for a metal mass fraction of $Z=0.014$. The model parameters are representative of the Mira regime, and the plasma frequency and opacity profiles are shown in Fig.~\ref{fig:mira} in Appendix~\ref{app:mira_profile}. For $\mdp=0.5\,\mathrm{meV}$, the resonant electron density is $n_e^{\rm res}\simeq1.8\times10^{14}\,\mathrm{cm^{-3}}$. The resonance lies in the hydrogen partial-ionization region at $R_{\rm res}\simeq373\,\Rsun$, where $|\partial\ln n_e/\partial r|_{\rm res}\simeq3.2\times10^{-12}\,\mathrm{cm^{-1}}$.

For $\eps=10^{-8.5}$, which is close to the upper limit imposed by solar cooling at $\mdp=0.5\,\mathrm{meV}$, the adopted profile yields a normal-incidence conversion depth of $\tau_0\simeq0.75$. Taking $\rhodm=10^5\,\mathrm{GeV/cm^3}$ and $\vdm=100\,\mathrm{km/s}$, we obtain
\begin{equation}
L_{\rm DM}\simeq7.8\times10^2\,\Lsun,
\qquad
\frac{L_{\rm DM}}{L}\simeq0.052,
\label{eq:Lmira}
\end{equation}
where $L=1.5\times10^4\,\Lsun$ is the luminosity of the model. Gravitational focusing is not included in this estimate. Owing to the large resonant area, the deposited power thus amounts to approximately $5\%$ of the stellar luminosity at the assumed DM density, although this does not by itself imply an equivalent increase in the emergent luminosity.

\begin{figure}[t]
\centering
\includegraphics[width=0.8\linewidth]{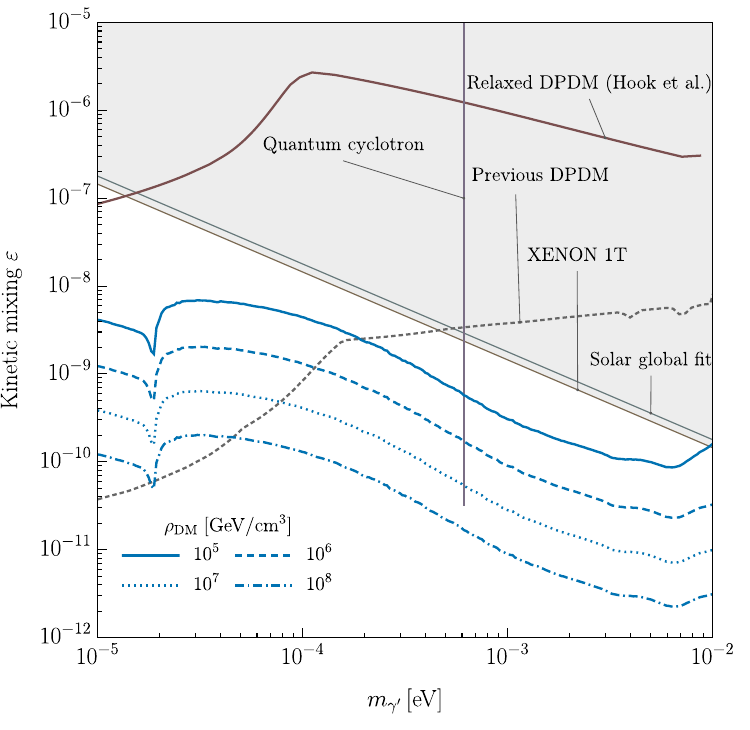}
\caption{Optimistic sensitivity projection for Mira variables based on the fractional luminosity criterion of Eq.~\eqref{eq:reach_criterion}, compared with the bounds shown in Fig.~\ref{fig:reach}. The curves are computed for a fixed illustrative envelope profile from the estimated resonant dark photon energy deposition, assuming a corresponding change in the mean emergent luminosity. The projections neglect dark photon emission and the resulting structural response of the star, and have not been validated by stable nonlinear Mira pulsation simulations.}
\label{fig:reach_Mira}
\end{figure}

At sub-meV masses, solar cooling constraints permit larger kinetic mixing parameters than at higher masses, because the bound weakens with decreasing mass in the low-mass scaling regime relevant to this calculation. This opens a complementary region of parameter space for resonant dark photon heating. Figure~\ref{fig:reach_Mira} presents an optimistic sensitivity projection based on the illustrative profile and the same fractional luminosity criterion as in Fig.~\ref{fig:reach}, with gravitational focusing included using the same prescription. The projected reach illustrates the potential advantage of the large resonant area, under the assumption that the deposited power produces a corresponding change in the mean stellar luminosity. However, the adopted percent-level criterion is substantially smaller than the scatter of the observed Mira period--luminosity relation~\cite{Whitelock:2008au}, and the stellar response has not been established by a stable nonlinear pulsation calculation. Figure~\ref{fig:reach_Mira} should therefore be interpreted as an optimistic illustration of the potential sensitivity rather than as a validated forecast of near-future observational constraints.

Nonlinear Mira models have been developed with alternative numerical approaches~\cite{Ireland:2008mn,Ireland2011DynamicalOM,Trabucchi2020ModellingLV}, but these employ different physical and numerical setups and are not implemented in the present analysis. The illustrative envelope profile allows us to estimate the resonant dark photon energy deposition, but the resulting pulsational response cannot be inferred from the absorbed power alone. In particular, convection and the thermal response of the hydrogen partial-ionization region can affect how the deposited energy modifies pulsational driving and damping. Equation~\eqref{eq:Lmira} therefore provides an estimate of the energy input, not a prediction of the corresponding change in the pulsation amplitude or mean luminosity of Mira variables.

The large population of Mira variables may partially compensate for the substantial scatter in their period--luminosity relation through a statistical analysis of multiple targets. If the deposited power in Eq.~\eqref{eq:Lmira} produced a persistent increase of $5.2\%$ in the mean bolometric luminosity, the corresponding logarithmic shift would be $\Delta\log_{10}L\simeq0.022\,\mathrm{dex}$. Whitelock et al.~\cite{Whitelock:2008au} report dispersions of $0.14$ and $0.15\,\mathrm{mag}$ in the LMC $K$-band period--luminosity relation for oxygen-rich and carbon-rich Miras, respectively, corresponding to approximately $0.056$ and $0.060\,\mathrm{dex}$ in logarithmic $K$-band luminosity. If the bolometric heating produces the same fractional shift in the $K$ band, and if comparable residual scatter applies to the target sample, Eq.~\eqref{eq:Z} implies that approximately $26$--$30$ targets would be required for a median expected significance of $Z_\text{sig}=2$ in the limit of a large reference sample. This illustrative estimate assumes a common signal and independent residuals; differences between the bolometric and band-limited responses, correlated calibration errors, and uncertainties in the DM environment and stellar response could substantially change the required sample size.

\section{Conclusions}
\label{sec:summary}

We have investigated resonant absorption of DPDM as a source of localized heating in pulsating stars. Dark photons in the meV mass range can deposit energy near the partial ionization layers that drive classical Cepheids, RR Lyrae stars, and type II Cepheids. The dark photon mass selects the electron density of the resonant layer, linking a particle parameter to the location of energy exchange in the stellar envelope. We quantify the resulting pulsation response with nonlinear MESA calculations that introduce absorption and emission from a common reference model for each stellar class.

For dark photon masses around $\mdp=1\,\rm meV$, a reference density $\rhodm=10^5\,\gcc$, kinetic mixing $\eps=10^{-9}$ and incident speed $\vdm=100\,\mathrm{km/s}$, without gravitational focusing, the classical Cepheid luminosity amplitude changes at the percent level while its period and mean radius respond more weakly. The RR Lyrae benchmark  exhibits sub-percent-level amplitude changes, and the selected type II Cepheid model also has a sub-percent response. Both suppression and enhancement occur as the resonance moves through the envelope, making the spatial and temporal distribution of the heating important. 
The absorbed power saturates at a geometric limit once the resonant conversion depth exceeds order unity, at a value of $\eps$ that depends on the dark photon mass and the stellar profile. Beyond this point, larger kinetic mixing cannot compensate for a low incident DM energy flux.
Emission continues to increase with the mixing parameter at fixed stellar structure and must be included when interpreting the total response.

The Galactic center and $\omega$ Centauri provide candidate environments for this search, but the densities experienced by individual stars remain conditional on the DM distribution and their true positions. The response thresholds and sample estimates presented here specify observational and modeling requirements rather than new exclusion limits from stellar data. Tests using individual stars or populations must connect the bolometric predictions to observed light curves and account for composition, calibration, and environmental uncertainties. Mira variables illustrate how an extended envelope can increase the available absorbed power, while a nonlinear pulsation calculation is needed to determine their response. These results motivate targeted observations and stellar calculations that connect a possible DM concentration to a measurable departure in pulsation properties.

\acknowledgments
JHC is supported by Seoul National University under Grant No.~0426-20260011. HDK acknowledges support from the Institute for Basic Science (IBS) under project code IBS-R018-D1. TK, HDK and JP are supported by NRF of Korea grant, RS-2026-25490769.
We thank the developers of MESA for making their code publicly available at \url{https://docs.mesastar.org/en/latest/index.html}.

\paragraph{Data availability.}
The MESA inlists and source-term implementation are made available at \url{https://github.com/Jaeyoung0629/Cepheid_with_DP}.

\clearpage

\appendix

\section{Supplementary stellar responses and profiles}
\label{sec:supp}

\subsection{Mean luminosity response}
\label{app:mean_luminosity}

\begin{figure}[t]
    \centering
    \includegraphics[width=\linewidth]{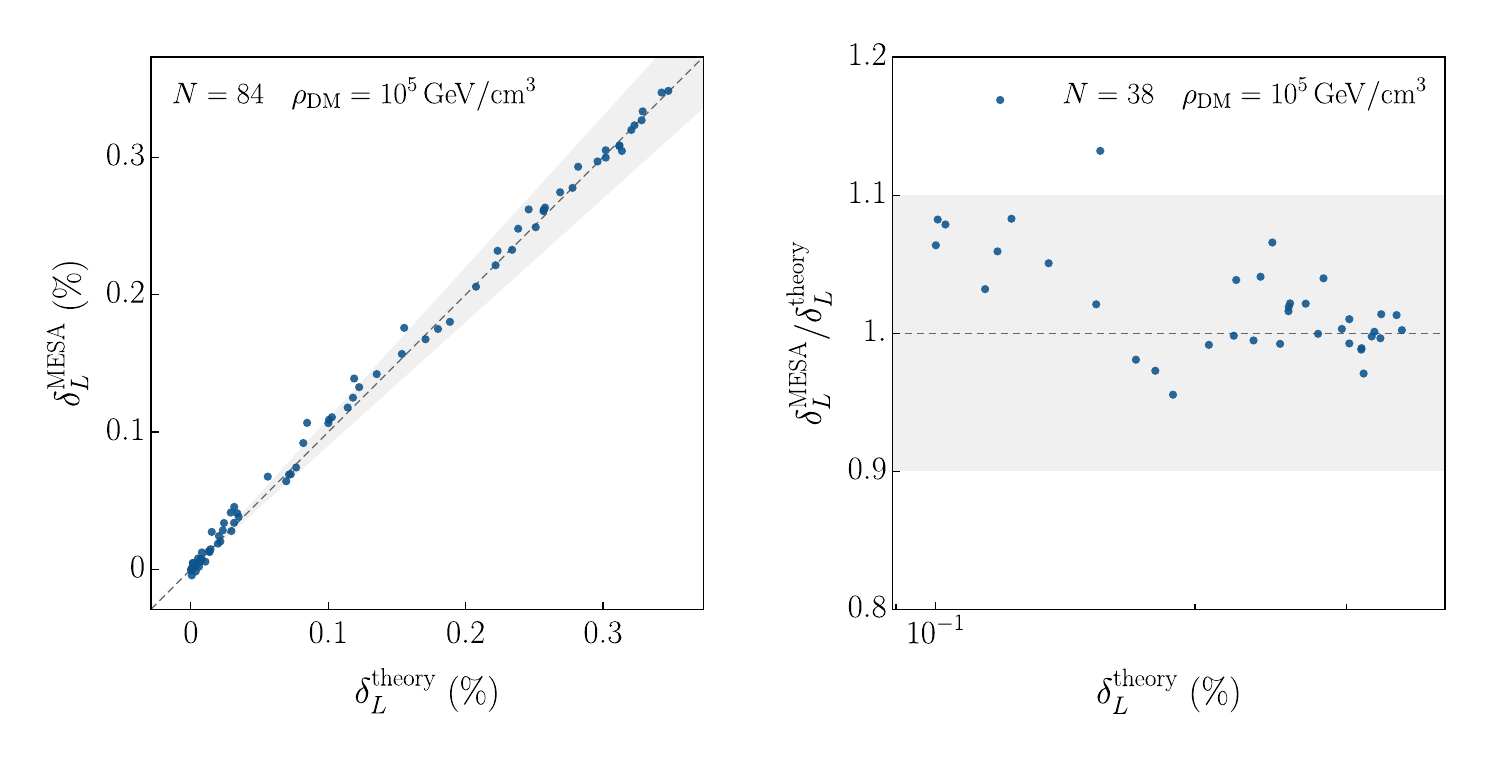}
    \caption{Comparison between the theoretical estimate and the numerical mean luminosity response at $\rhodm=10^5\,\mathrm{GeV/cm^3}$. Left panel: The dashed line indicates equality, and the shaded region corresponds to deviations within $10\%$ of the theoretical estimate. This $10\%$ band is a reference tolerance for the agreement between theory and simulation and does not represent a statistical or numerical uncertainty. Each point represents one of 84 simulated configurations in the parameter range $10^{-4}\leq \mdp/\mathrm{eV}\leq10^{-2}$ and $10^{-10}\leq\eps\leq5\times10^{-7}$, selected from fixed-$\eps\mdp$ scans, fixed-$\eps$ mass scans, and additional samples at $\mdp=1\,\mathrm{meV}$. Right panel: the ratio of the two changes for the 38 configurations satisfying $\delta_L^{\rm theory}>0.1\%$, which are most relevant observationally. Smaller responses are harder to observe and more sensitive to numerical uncertainties. The numerical luminosities are averaged over the retained pulsation cycles.}
    \label{fig:meanL_comparison}
\end{figure}

Figure~\ref{fig:meanL_comparison} compares the theoretical mean luminosity estimate with the numerical response for the sampled configurations discussed in Sec.~\ref{sec:results:cc}. If the envelope has thermally relaxed and changes in other energy sources and losses are negligible, the additional surface luminosity is approximately the cycle-averaged absorbed power. The points follow the expected trend, supporting this estimate in the sampled regime.

To compare, we consider 84 parameter configurations at a fixed dark matter density of $\rho_{\rm DM}=10^5\,\mathrm{GeV/cm^{3}}$. The first set consists of 41 configurations with $\eps\mdp=\{1,1.4,1.8,5,10,50\}\times10^{-12}\,\mathrm{eV}$ and $\mdp=\{0.1,0.3,0.6,1,3,6,10\}\,\mathrm{meV}$, excluding the combination $(\mdp,\eps\mdp)=(0.6\,\mathrm{meV},5\times10^{-12}\,\mathrm{eV})$ which was not simulated. The second set comprises 36 configurations obtained from all combinations of $\mdp=\{0.7,0.8,0.9,1.05,1.7,2\}\,\mathrm{meV}$ and $\eps=\{2,4,6,10,20,40\}\times10^{-9}$. Finally, seven additional configurations at $\mdp=1\,\mathrm{meV}$ are included, with $\eps=\{2,3,4,6,20,22.36,40\}\times10^{-9}$. These configurations span $10^{-4}\leq \mdp/\mathrm{eV}\leq10^{-2}$ and $10^{-10}\leq\eps\leq5\times10^{-7}$. For this validation, both the theoretical predictions and the MESA simulations employ the single-crossing prescription. This comparison tests the stellar luminosity response to dark photon heating and cooling, which is expected to remain applicable under the two-crossing prescription adopted in the main text.

For each configuration, let $\bar L_{\rm target}$ and $\bar L_{\rm ref}$ denote the mean luminosities of the target and corresponding reference runs, obtained with the averaging procedure in Sec.~\ref{sec:sim:source}. We define $L_0\equiv\bar L_{\rm ref}$ and $\Delta L_{\rm MESA}\equiv\bar L_{\rm target}-\bar L_{\rm ref}$. The quantity $\Delta L_{\rm theory}$ denotes the theoretical estimate of the additional mean luminosity. The theoretical luminosity is calculated with the expression in Sec.~\ref{sec:absorption:power} and the profile. The fractional changes are $\delta_L^{\rm MESA}\equiv\Delta L_{\rm MESA}/L_0$ and $\delta_L^{\rm theory}\equiv\Delta L_{\rm theory}/L_0$.

\begin{figure}
    \centering
    \includegraphics[width=0.85\linewidth]{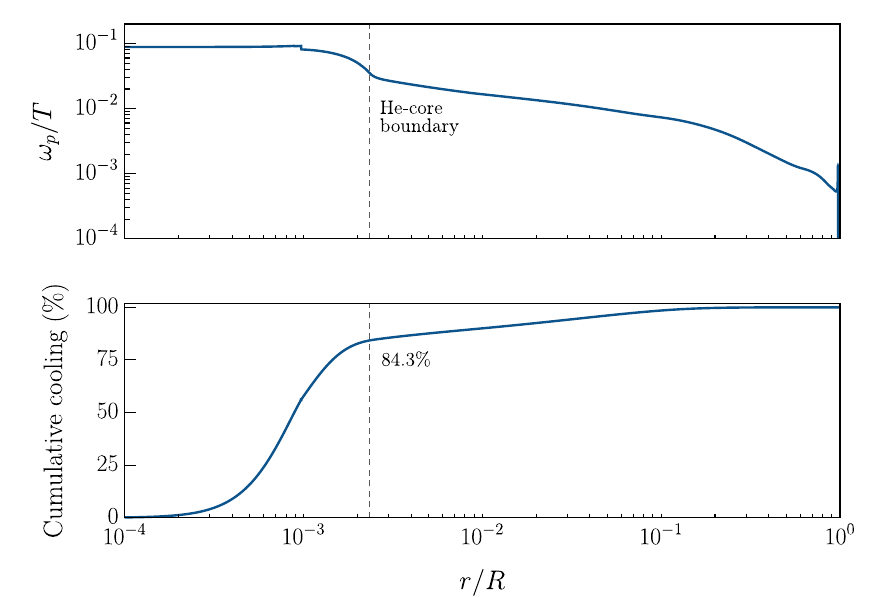}
    \caption{Validity of the dark photon emission approximation for the reference classical Cepheid model evolved without dark photon effects. Upper panel: Ratio $\omega_p/T$ as a function of the fractional stellar radius $r/R$, where $T$ is expressed in energy units. The ratio satisfies $\omega_p/T\lesssim0.093$ throughout the stellar profile. Lower panel: Cumulative fraction of the total dark photon cooling luminosity emitted within radius $r$, expressed as a percentage and calculated using the first expression in Eq.~\eqref{eq:cool}. The vertical dashed line marks the He-core boundary, which encloses $84.3\%$ of the total cooling luminosity. The total cooling luminosity obtained from the full expression is $L_{\gamma'}\simeq9.58\,L_\odot[\eps\mdp/(10^{-11}\,\mathrm{eV})]^2$. The approximate expression overestimates this value by approximately $3.8\%$.}
    \label{fig:cooling_approx_validity}
\end{figure}

Dark photon emission is included in the numerical simulations as a local cooling term, following the approximation given in Eq.~\eqref{eq:cool}. The validity of this approximation for our reference classical Cepheid model is illustrated in Fig.~\ref{fig:cooling_approx_validity}, which shows the radial dependence of the ratio $\omega_p/T$ and the cumulative contribution to the dark photon cooling luminosity. Throughout the stellar profile, $\omega_p/T\lesssim0.093$. For our reference classical Cepheid model, the solar global fit $\eps\mdp\lesssim1.8\times10^{-12}\,\mathrm{eV}$ implies a maximum cooling luminosity of about $0.3\,L_\odot$. This is well below the absorbed power of $31\,L_\odot$ estimated for the benchmark in Eq.~\eqref{eq:LDMbench}.

\subsection{Additional pulsation responses}
\label{app:additional_responses}

\begin{figure}[t]
    \centering
    \includegraphics[width=0.85\linewidth]{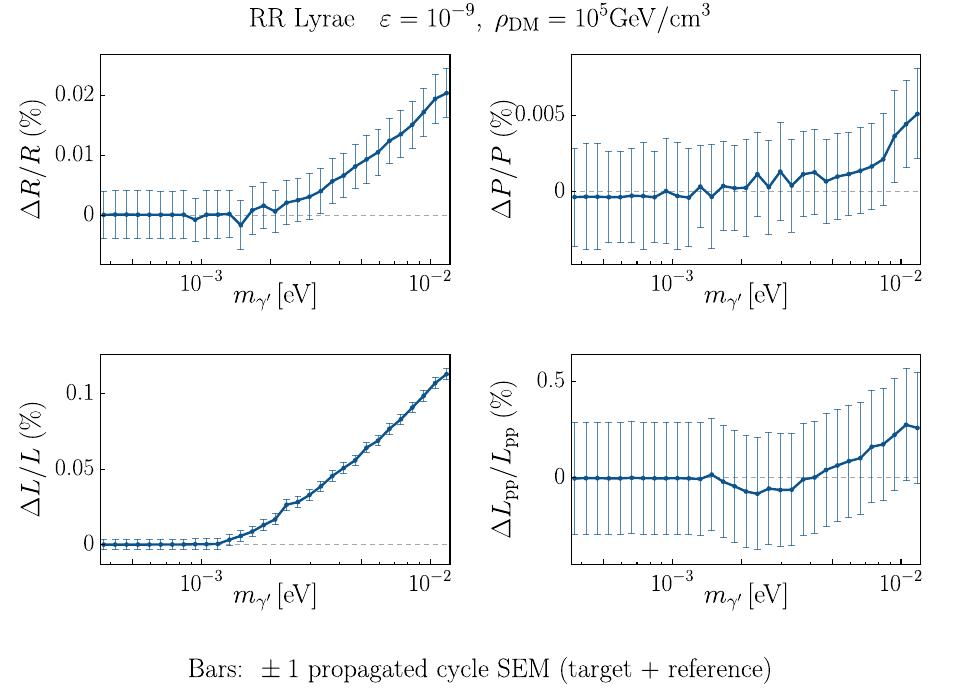}
    \caption{Fractional changes in the mean radius, period, mean luminosity, and luminosity amplitude of the RR Lyrae benchmark in Table~\ref{tab:bench}, as functions of the dark photon mass. The mixing is fixed at $\eps=10^{-9}$. The calculations use $\rhodm=10^5\,\mathrm{GeV/cm^3}$ and $\vdm=100\,\mathrm{km/s}$ without gravitational focusing. Error bars show uncertainties propagated from the standard errors of the mean (SEMs) of the target and reference runs, estimated from the retained pulsation cycles in each run.}
    \label{fig:rrl}
\end{figure}

\begin{figure}[t]
    \centering
    \includegraphics[width=0.85\linewidth]{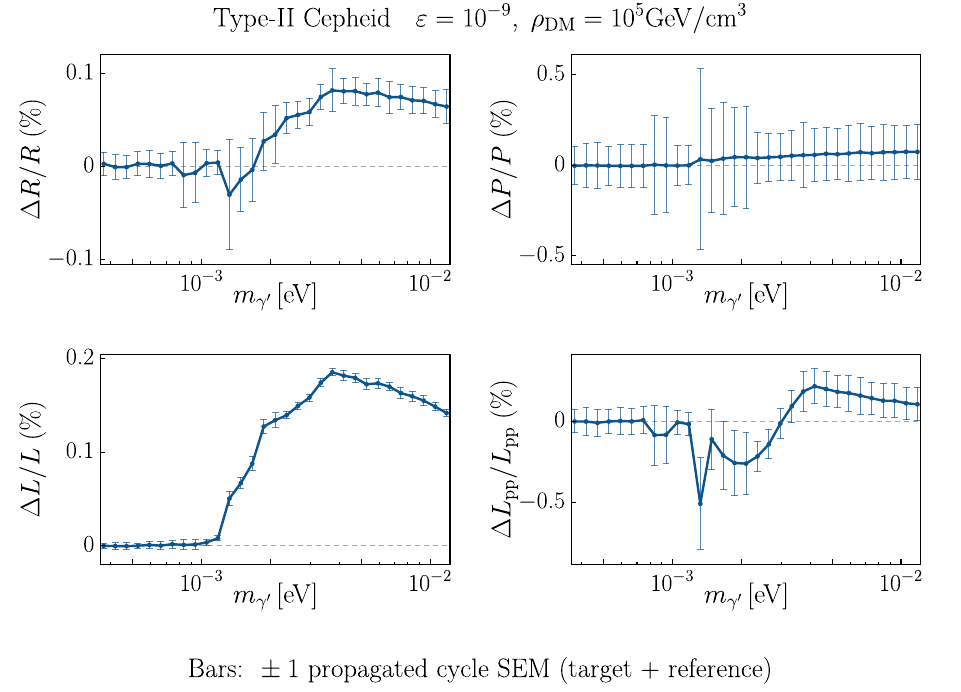}
    \caption{The same observables and DM assumptions as in Fig.~\ref{fig:rrl}, evaluated for the type II Cepheid benchmark in Table~\ref{tab:bench}. The mixing is fixed at $\eps=10^{-9}$.}
    \label{fig:t2c}
\end{figure}

Figures~\ref{fig:rrl} and~\ref{fig:t2c} provide the full responses of the RR Lyrae and type II Cepheid benchmarks discussed in Sec.~\ref{sec:results:compare}. The calculations use $\eps=10^{-9}$, $\rhodm=10^5\,\mathrm{GeV/cm^3}$, and $\vdm=100\,\mathrm{km/s}$ without gravitational focusing. Each observable is compared with the corresponding reference model evolved without dark photon effects, using the averaging procedure in Sec.~\ref{sec:sim:source}.

\begin{figure}[t]
    \centering
    \includegraphics[width=0.9\linewidth]{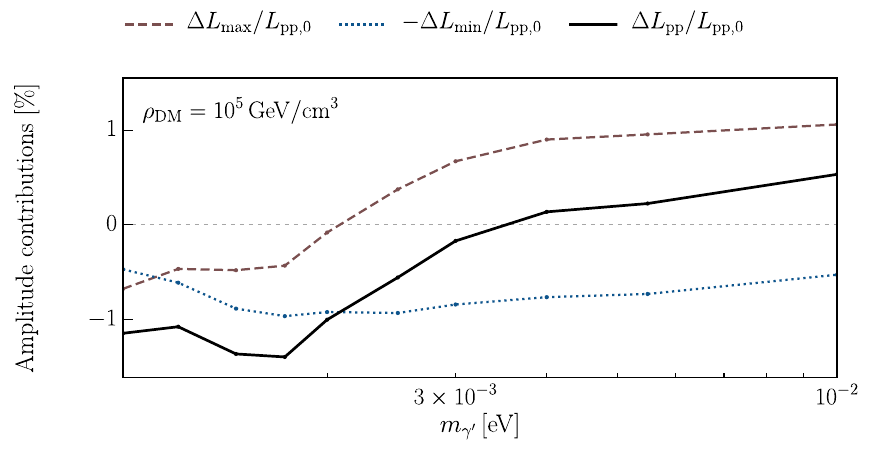}
    \caption{Contributions to the luminosity amplitude response of the classical Cepheid benchmark at $\eps=10^{-9}$, $\rhodm=10^5\,\mathrm{GeV/cm^3}$, and $\vdm=100\,\mathrm{km/s}$ without gravitational focusing. The change in maximum luminosity $\Delta L_{\max}$ is shown by the dashed curve, and the negative change in minimum luminosity $-\Delta L_{\min}$ by the dotted curve. Their sum gives $\Delta L_{\rm pp}$, shown by the solid curve. All contributions are normalized to the reference amplitude $L_{{\rm pp},0}$.}
    \label{fig:pp_min_max}
\end{figure}

For the classical Cepheid benchmark, a complementary diagnostic separates the change in luminosity amplitude into contributions from the maximum and minimum luminosities through $\Delta L_{\rm pp}=\Delta L_{\max}-\Delta L_{\min}$. Figure~\ref{fig:pp_min_max} shows these contributions. A larger mean luminosity need not imply a larger amplitude because both extrema can move. This decomposition identifies the parts of the light curve responsible for the amplitude change, while the associated changes in driving and damping require information about the stellar envelope and the phase of the energy exchange.

\subsection{Illustrative Mira envelope}
\label{app:mira_profile}

\begin{figure}[t]
    \centering
    \includegraphics[width=0.85\linewidth]{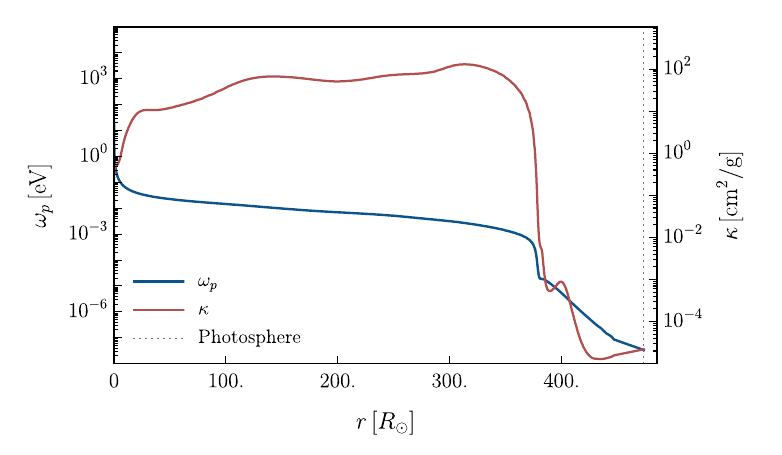}
    \caption{Plasma frequency and opacity as functions of radius in the illustrative Mira envelope with metal mass fraction $Z=0.014$. The resonance for $\mdp=0.5\,\mathrm{meV}$ lies in the hydrogen ionization region. The profile is a snapshot and does not represent a validated stable nonlinear pulsation cycle.}
    \label{fig:mira}
\end{figure}

Figure~\ref{fig:mira} gives the plasma frequency and opacity profiles of the illustrative Mira envelope used for the absorbed-power estimates in Sec.~\ref{sec:mira}. The resonance at $\mdp=0.5\,\mathrm{meV}$ overlaps the hydrogen ionization region. This snapshot identifies the resonance location and local density gradient used in the heating estimate, but does not determine a nonlinear pulsation response.

\section{Physics of radial pulsation and the $\kappa$ mechanism}
\label{app:pulsation}

This appendix collects the physical relations used to interpret the nonlinear calculations. The simple scalings below describe equilibrium structures or small perturbations about them. Predicting a finite pulsation amplitude requires the full energy transport and hydrodynamics, as implemented in Sec.~\ref{sec:sim}. More complete treatments of stellar pulsation are given in Refs.~\cite{Cox_1980,Catelan:2015}.

\subsection{Stellar classes and the instability strip}

The classical instability strip is the region of the Hertzsprung--Russell diagram in which particular stellar structures support self-excited pulsation through partial ionization in their envelopes. Classical Cepheids are young, intermediate-mass stars that cross this region during post-main-sequence evolution, including crossings associated with blue loops during core helium burning. RR Lyrae stars are low-mass, core-helium-burning horizontal-branch stars. Type II Cepheids are low-mass stars in later evolutionary phases, including post-horizontal-branch crossings. The relation between a star's evolutionary state and its passage through the strip depends on its mass, composition, rotation, and evolutionary history.

The classes share aspects of their envelope driving but have different masses, luminosities, and density profiles. Their useful period--luminosity relations also depend on photometric band, composition, and the pulsation mode. These differences motivate using a separate reference model and a class-specific observational calibration for each population.

\subsection{Period--mean-density relation}

A simple shell model illustrates the dynamical timescale of radial pulsation. Consider a shell of mass $M_{\rm sh}$ at radius $r$, enclosing a gravitating mass $M\gg M_{\rm sh}$ and acted on by an interior pressure $P$. Neglecting external pressure, its equation of motion is
\begin{equation}
    M_{\rm sh}\ddot r
    =4\pi r^2P-\frac{GMM_{\rm sh}}{r^2},
\end{equation}
where $G$ is Newton's constant and dots denote time derivatives. The equilibrium values $r_0$ and $P_0$ satisfy $4\pi r_0^2P_0=GMM_{\rm sh}/r_0^2$. For an illustrative homologous compression, the interior gas density varies as $\rho\propto r^{-3}$. An adiabatic perturbation therefore obeys $\delta P/P_0=\Gamma_1\delta\rho/\rho=-3\Gamma_1\delta r/r_0$, where $\Gamma_1=(\partial\ln P/\partial\ln\rho)_s$ is the first adiabatic exponent and $s$ is the specific entropy. Linearizing the shell equation gives
\begin{equation}
    \delta\ddot r
    =-(3\Gamma_1-4)\frac{GM}{r_0^3}\,\delta r
    =-(3\Gamma_1-4)\frac{4\pi}{3}G\bar\rho\,\delta r,
    \label{eq:app:osc}
\end{equation}
where $\bar\rho=3M/(4\pi r_0^3)$ is the mean density enclosed by the shell. For $\Gamma_1>4/3$, this model has an oscillatory solution. Identifying the equilibrium radius with the characteristic stellar radius $R$, its period $\Pi$ is
\begin{equation}
    \Pi=2\pi\left[(3\Gamma_1-4)\frac{GM}{R^3}\right]^{-1/2},
    \qquad
    \mathcal{Q}\equiv\Pi\left(\frac{GM}{R^3}\right)^{1/2}
    =\frac{2\pi}{\sqrt{3\Gamma_1-4}}.
    \label{eq:app:Q}
\end{equation}
Here $\mathcal{Q}$ is a dimensionless structural factor. For a realistic star, it depends on the internal structure and the radial mode rather than a single value of $\Gamma_1$, but the scaling $\Pi\propto\bar\rho^{-1/2}$ remains useful. A small change confined to the envelope can consequently change pulsation driving appreciably while producing only a small change in the period.

\subsection{Period, luminosity, temperature, and composition}

For a reference stellar structure, the bolometric luminosity satisfies $L=4\pi R^2\sigma_{\rm SB}T_{\rm eff}^4$, where $T_{\rm eff}$ is the effective temperature and $\sigma_{\rm SB}$ is the Stefan--Boltzmann constant. Combining this relation with the dynamical scaling gives
\begin{equation}
    \Pi\propto\mathcal{Q}\,L^{3/4}M^{-1/2}T_{\rm eff}^{-3}.
\end{equation}
A period--luminosity relation therefore also depends on mass, temperature, and the structural factor. If a restricted family of models has an approximate relation $L\propto M^{\alpha_M}$ and a slowly varying $\mathcal{Q}$, where $\alpha_M$ is the local mass--luminosity slope for that family, this becomes $\Pi\propto L^{3/4-1/(2\alpha_M)}T_{\rm eff}^{-3}$. An evolved stellar population need not share a universal value of $\alpha_M$.

A commonly calibrated form incorporates composition explicitly,
\begin{equation}
    \log_{10}\frac{\Pi}{\mathrm{d}}
    =a+b\log_{10}\frac{L}{\Lsun}
    +c\log_{10}\frac{T_{\rm eff}}{T_{\rm ref}}
    +d_Z[\mathrm{Fe/H}],
\end{equation}
where $\mathrm{d}$ denotes one day, $T_{\rm ref}$ is a fixed reference temperature, and 
coefficients $a$, $b$, $c$, and $d_Z$ are of comparable orders of magnitude and are determined by fitting the relation separately for each stellar class and pulsation mode.
The abundance $[\mathrm{Fe/H}]$ is the logarithmic iron-to-hydrogen ratio relative to the solar value. Such relations are determined using stellar models and observations~\cite{de2022}. Observational calibrations can use color or Wesenheit magnitudes to account for temperature and extinction, with a treatment appropriate to the photometric bands and population. Additional DM heating can change the position of a star relative to a calibration that does not include this heat source, but the residual must be evaluated together with changes in temperature, composition, and pulsation properties.

\subsection{Thermal response of the envelope}
\label{app:thermal_response}

The thermal time of the material above enclosed mass coordinate $m$ can be estimated as
\begin{equation}
    t_{C_PT}(m)\simeq\frac{1}{L}\int_m^M c_P(m')T(m')\,dm',
\end{equation}
where $M$ is the total stellar mass, $m'$ is the integration mass coordinate, $T$ is the local temperature, and $c_P$ is the specific heat capacity at constant pressure. The estimate assumes that the luminosity $L$ is approximately constant through the overlying material~\cite{passy2012}. It measures a thermal readjustment time rather than the growth or damping time of a pulsation mode.

Layers with $t_{C_PT}\gg\Pi$ exchange relatively little heat over a cycle and respond approximately adiabatically, while those with $t_{C_PT}\ll\Pi$ can exchange heat rapidly. The transition near $t_{C_PT}\sim\Pi$ provides favorable conditions for a thermal driving mechanism, but the work also depends on the phase and spatial distribution of the heat exchange. These comparisons do not fix the sign of an amplitude change by themselves. A heat source can also modify the mean structure on a longer timescale even when its direct contribution to oscillatory driving is small.

\begin{figure}[t]
    \centering
    \begin{minipage}[c]{0.48\linewidth}
        \centering
        \includegraphics[width=\linewidth]{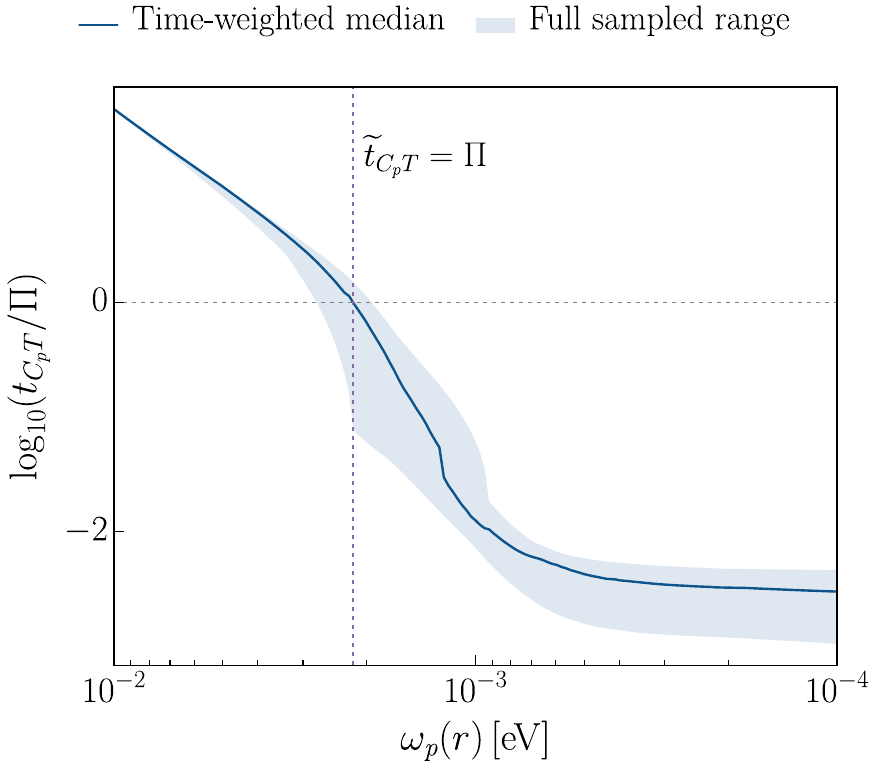}
    \end{minipage}
    \hfill
    \begin{minipage}[c]{0.48\linewidth}
        \centering
        \includegraphics[width=\linewidth]{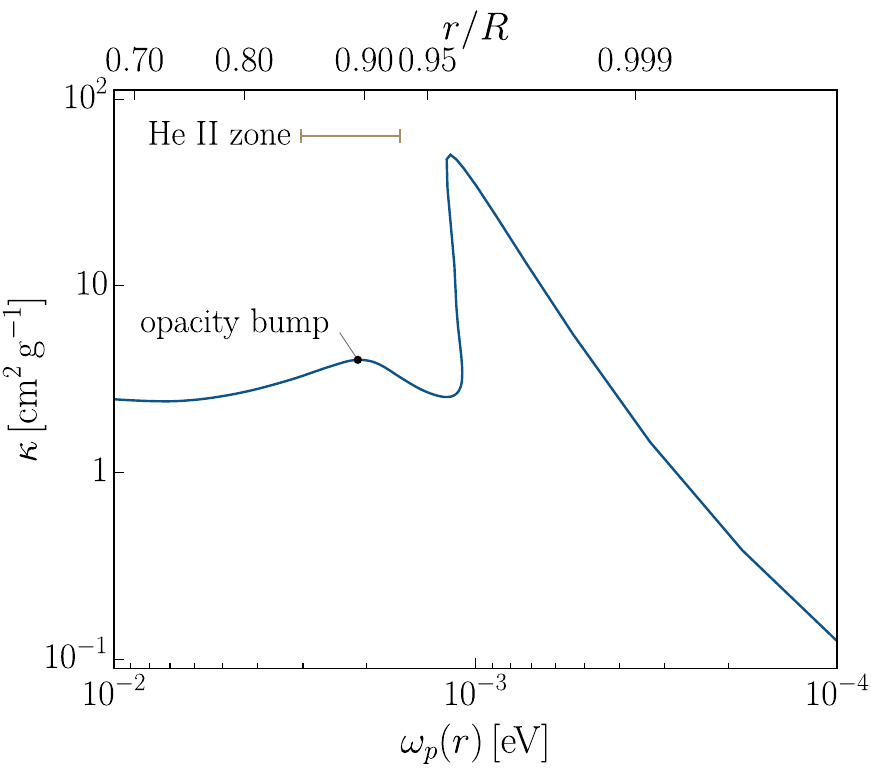}
    \end{minipage}
    \caption{Thermal timescales and opacity structure of the reference classical Cepheid envelope. Left panel: Thermal time relative to the pulsation period, $\log_{10}(t_{C_pT}/\Pi)$, as a function of the local plasma frequency, with $t_{C_pT}$, $\Pi$ defined in the text. The solid curve is the time-weighted pointwise median, and the shading spans the sampled range over the selected pulsation cycles. The horizontal dashed line marks $t_{C_pT}=\Pi$, and the vertical dashed line marks the frequency at which the median reaches this value. Right panel: Opacity profile in the final saved snapshot of the saturated pulsation period. The upper scale gives $r/R$, where $R$ is the photospheric radius of that snapshot; ticks are shown only where the frequency--radius mapping is unique. The dot marks the deeper He~II region associated opacity bump ($T\simeq4.3\times10^4\,\mathrm{K}$, $r/R\simeq0.89$), while the larger peak lies in the cooler outer envelope ($T\simeq1.1\times10^4\,\mathrm{K}$, $r/R\simeq0.997$). The capped horizontal bar indicates the He~II partial ionization region.}
    \label{fig:thermal_time}
\end{figure}

Figure~\ref{fig:thermal_time} illustrates the thermal structure and resonance locations in the classical Cepheid benchmark envelope from the saturated reference run. The thermal time increases toward layers with larger plasma frequency, so a lower dark photon mass selects outer layers where heat can be exchanged rapidly, while a larger mass places the resonance in material with a longer thermal response time. The electron density gradient also affects the conversion depth through Eq.~\eqref{eq:tau}.

\subsection{The $\kappa$ and $\gamma$ mechanisms}

In an optically thick layer, radiative diffusion gives the radiative energy flux
\begin{equation}
    F_{\rm rad}
    =-\frac{16\sigma_{\rm SB}T^3}{3\kappa\rho}\frac{dT}{dr},
    \label{eq:app:diff}
\end{equation}
where $r$ is radius, $\rho$ is the local mass density, and $\kappa$ is the Rosseland mean opacity. Compression can temporarily inhibit the radiative flux if the opacity increases sufficiently, retaining heat during part of the cycle. When the heat exchange has the appropriate phase relative to the temperature variation, it supplies thermal work as described by Eq.~\eqref{eq:work}.

An opacity increase on compression is not a generic property of stellar gas. For illustration, Kramers' free-free scaling in a fully ionized gas is $\kappa\propto\rho T^{-7/2}$~\cite{prialnik2000introduction}. For an ideal monatomic gas undergoing adiabatic compression, $T\propto\rho^{2/3}$, so this illustrative opacity decreases as $\rho^{-4/3}$. The behavior of a partial ionization layer must instead be evaluated with its actual equation of state and opacity.

Partial ionization changes both the thermodynamic response and the opacity. Energy absorbed in ionization reduces the temperature rise during compression, lowering $\Gamma_3-1=(\partial\ln T/\partial\ln\rho)_s$, the effect commonly associated with the $\gamma$ mechanism. The accompanying opacity response can restrict radiative heat transport and produce the $\kappa$ mechanism. In classical Cepheids, RR Lyrae stars, and the type II Cepheids considered here, the second helium ionization region, He$^+\rightarrow$He$^{2+}$, near $T\sim5\times10^4\,\mathrm{K}$ is an important driving region, with contributions from other partial ionization layers depending on the stellar structure~\cite{Cox_1980,Catelan:2015}. The net work includes damping elsewhere in the star, so the existence of an ionization region alone is insufficient to establish instability.

\subsection{Edges of the instability strip}

The hot and cool boundaries of the classical instability strip reflect changes in this balance. Toward the hot boundary, the relevant ionization layers lie closer to the surface and contain too little mass and thermal energy to sustain effective heat trapping. Toward the cool boundary, convective heat transport and turbulent dissipation modify the phase and magnitude of the energy exchange and can suppress the He II driving of these variables. These mechanisms depend on the envelope structure and the convection treatment.

The radiative temperature gradient is the gradient that would be required for radiation alone to carry the total local luminosity $L_r$. Combining Eq.~\eqref{eq:app:diff} with hydrostatic equilibrium gives
\begin{equation}
    \nabla_{\rm rad}
    \equiv\left(\frac{d\ln T}{d\ln P}\right)_{\rm rad}
    =\frac{3\kappa P L_r}{64\pi\sigma_{\rm SB}GmT^4},
\end{equation}
where $P$ is the local pressure and $m$ is the enclosed mass. For locally homogeneous composition, convection is favored when $\nabla_{\rm rad}>\nabla_{\rm ad}$, where $\nabla_{\rm ad}=(\partial\ln T/\partial\ln P)_s$ is the adiabatic temperature gradient. Predicting the amplitude and cool boundary requires the time-dependent interaction between convection and pulsation, motivating the numerical treatment used in Sec.~\ref{sec:sim}.

\section{Statistical estimates}
\label{app:stats}

The following estimates quantify an idealized comparison of stellar residuals. Let $M$ and $N$ denote the numbers of reference and target stars, respectively. Within each sample, assume independent Gaussian residuals with known common standard deviation $\sigma$. The reference residuals have mean zero under both hypotheses, while the target residuals have mean zero under the standard hypothesis and mean $\mu$ under the signal hypothesis. The residual and hence $\mu$ and $\sigma$ must use the same observable and units. These quantities describe the scatter among observed stars and their reference predictions, rather than the sampling errors of individual numerical pulsation runs.

Denote the two sample means by $\bar S_0$ and $\bar S_1$ and their difference by $D=\bar S_1-\bar S_0$. Its variance is
\begin{equation}
    V\equiv\operatorname{Var}(D)
    =\sigma^2\left(\frac{1}{N}+\frac{1}{M}\right).
\end{equation}
For a specified nonzero signal with known sign, the oriented statistic $\mathcal{T}=\operatorname{sgn}(\mu)D/\sqrt{V}$ is standard normal under the null hypothesis and has mean $|\mu|/\sqrt{V}$ and unit variance under the signal hypothesis. Here $\operatorname{sgn}(\mu)$ is the sign of the predicted shift. The median expected significance is therefore
\begin{equation}
    Z_\text{sig}=\frac{|\mu|}{\sqrt{V}},
\end{equation}
which gives Eq.~\eqref{eq:Z}. This use of an expected shift is consistent with the expected-significance approach discussed in Ref.~\cite{Cowan:2010js}.

For a chosen significance threshold $Z_*$, solving for the target sample size gives
\begin{equation}
    N=\left[\frac{\mu^2}{Z_*^2\sigma^2}-\frac{1}{M}\right]^{-1}.
\end{equation}
This expression requires a positive denominator. At fixed reference sample size, the maximum attainable median significance as $N\rightarrow\infty$ is $Z_{\max}=|\mu|\sqrt{M}/\sigma$. The required sample size diverges when the requested threshold approaches this value. Finite values of $N$ are rounded upward to an integer.

\begin{figure}[t]
    \centering
    \includegraphics[width=0.75\linewidth]{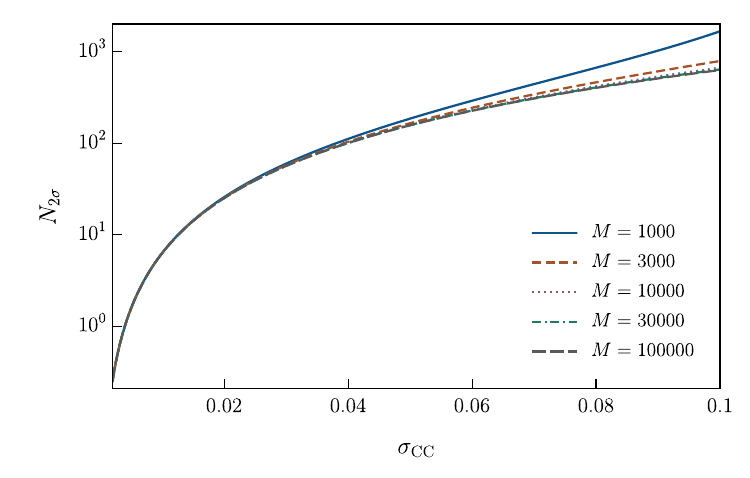}
    \caption{Required target sample size for a median expected significance of $Z=2$, as a function of the logarithmic residual scatter for an illustrative classical Cepheid amplitude shift of $|\mu|=0.008\,\mathrm{dex}$. The curves correspond to different reference sample sizes $M$ and assume independent residuals with a common scatter.}
    \label{fig:Nsize}
\end{figure}

Figure~\ref{fig:Nsize} illustrates the required target sample size as a function of residual scatter for $|\mu|=0.008\,\mathrm{dex}$ and $Z_*=2$, with different reference sample sizes $M$. It visualizes the sample-size relation above and the sensitivity floor set by a finite reference sample.

The median expected significance is distinct from the probability of exceeding a detection threshold. Under the assumptions above, the probability that $\mathcal{T}>Z_*$ under the signal hypothesis is $\Phi(Z-Z_*)$, where $\Phi$ is the cumulative distribution function of a standard normal variable. Setting the median significance equal to the threshold therefore gives a detection probability of $50\%$. A higher probability requires a larger expected significance and usually a larger sample. These expressions describe a test of the specified residual model and are not exclusion limits obtained from an observed stellar sample.

For several independent classes indexed by $i$, let the class fraction $f_i$ be the same in the target and reference samples, with $\sum_i f_i=1$. The corresponding numbers are $N_i=f_iN$ and $M_i=f_iM$. Suppose class $i$ has a known predicted shift $\mu_i$ and standard deviation $\sigma_i$. The difference of its sample means, $D_i=\bar S_{1,i}-\bar S_{0,i}$, then has variance
\begin{equation}
    V_i=\frac{\sigma_i^2}{f_i}\left(\frac{1}{N}+\frac{1}{M}\right).
\end{equation}
The weighted statistic $\mathcal{T}=\sum_i w_iD_i/(\sum_i w_i^2V_i)^{1/2}$ is standard normal under the null hypothesis. Its mean under the specified signal is maximized by $w_i\propto\mu_i/V_i$. The predicted shifts, including their signs, therefore determine the weights. The combined median expected significance, denoted by $Z_N$, satisfies
\begin{equation}
    Z_N^2=\sum_i\frac{\mu_i^2}{V_i}
    =\frac{\mathcal{I}}{1/N+1/M},
    \qquad
    \mathcal{I}\equiv\sum_i f_i\left(\frac{\mu_i}{\sigma_i}\right)^2,
\end{equation}
where $\mathcal{I}$ is the information per star for this idealized mixture. The target sample needed for median significance $Z_N$ is
\begin{equation}
    N=\left(\frac{\mathcal{I}}{Z_N^2}-\frac{1}{M}\right)^{-1},
\end{equation}
again requiring a positive denominator. Different class fractions in the two samples are accommodated by using their actual $N_i$ and $M_i$ in $V_i=\sigma_i^2(1/N_i+1/M_i)$ rather than the simplified expression above. A complete analysis must also account for correlations, uncertain stellar predictions, and the variation of the signal among individual targets.

\bibliographystyle{JHEP}
\bibliography{references}

\providecommand{\href}[2]{#2}\begingroup\raggedright\begin{thebibliography}{100}

\bibitem{Bertone:2004pz}
G.~Bertone, D.~Hooper and J.~Silk, \emph{{Particle dark matter: Evidence, candidates and constraints}}, \href{http://dx.doi.org/10.1016/j.physrep.2004.08.031}{\emph{Phys. Rept.} {\bf 405} (2005) 279--390}, [\href{https://arxiv.org/abs/hep-ph/0404175}{{\tt hep-ph/0404175}}].

\bibitem{Planck:2018vyg}
{\scshape Planck} collaboration, N.~Aghanim et~al., \emph{{Planck 2018 results. VI. Cosmological parameters}}, \href{http://dx.doi.org/10.1051/0004-6361/201833910}{\emph{Astron. Astrophys.} {\bf 641} (2020) A6}, [\href{https://arxiv.org/abs/1807.06209}{{\tt 1807.06209}}].

\bibitem{Graham:2015rva}
P.~W. Graham, J.~Mardon and S.~Rajendran, \emph{{Vector Dark Matter from Inflationary Fluctuations}}, \href{http://dx.doi.org/10.1103/PhysRevD.93.103520}{\emph{Phys. Rev. D} {\bf 93} (2016) 103520}, [\href{https://arxiv.org/abs/1504.02102}{{\tt 1504.02102}}].

\bibitem{Okun:1982xi}
L.~B. Okun, \emph{{Limits of Electrodynamics: Paraphotons?}}, {\emph{Sov. Phys. JETP} {\bf 56} (1982) 502}.

\bibitem{Holdom:1985ag}
B.~Holdom, \emph{{Two U(1)'s and Epsilon Charge Shifts}}, \href{http://dx.doi.org/10.1016/0370-2693(86)91377-8}{\emph{Phys. Lett. B} {\bf 166} (1986) 196--198}.

\bibitem{An:2013yfc}
H.~An, M.~Pospelov and J.~Pradler, \emph{{New stellar constraints on dark photons}}, \href{http://dx.doi.org/10.1016/j.physletb.2013.07.008}{\emph{Phys. Lett. B} {\bf 725} (2013) 190--195}, [\href{https://arxiv.org/abs/1302.3884}{{\tt 1302.3884}}].

\bibitem{Redondo:2013lna}
J.~Redondo and G.~Raffelt, \emph{{Solar constraints on hidden photons re-visited}}, \href{http://dx.doi.org/10.1088/1475-7516/2013/08/034}{\emph{JCAP} {\bf 08} (2013) 034}, [\href{https://arxiv.org/abs/1305.2920}{{\tt 1305.2920}}].

\bibitem{Vinyoles:2015aba}
N.~Vinyoles, A.~Serenelli, F.~L. Villante, S.~Basu, J.~Redondo and J.~Isern, \emph{{New axion and hidden photon constraints from a solar data global fit}}, \href{http://dx.doi.org/10.1088/1475-7516/2015/10/015}{\emph{JCAP} {\bf 10} (2015) 015}, [\href{https://arxiv.org/abs/1501.01639}{{\tt 1501.01639}}].

\bibitem{An:2020bxd}
H.~An, M.~Pospelov, J.~Pradler and A.~Ritz, \emph{{New limits on dark photons from solar emission and keV scale dark matter}}, \href{http://dx.doi.org/10.1103/PhysRevD.102.115022}{\emph{Phys. Rev. D} {\bf 102} (2020) 115022}, [\href{https://arxiv.org/abs/2006.13929}{{\tt 2006.13929}}].

\bibitem{XENON:2021qze}
{\scshape XENON} collaboration, E.~Aprile et~al., \emph{{Emission of single and few electrons in XENON1T and limits on light dark matter}}, \href{http://dx.doi.org/10.1103/PhysRevD.106.022001}{\emph{Phys. Rev. D} {\bf 106} (2022) 022001}, [\href{https://arxiv.org/abs/2112.12116}{{\tt 2112.12116}}].

\bibitem{Caputo:2021eaa}
A.~Caputo, A.~J. Millar, C.~A.~J. O'Hare and E.~Vitagliano, \emph{{Dark photon limits: A handbook}}, \href{http://dx.doi.org/10.1103/PhysRevD.104.095029}{\emph{Phys. Rev. D} {\bf 104} (2021) 095029}, [\href{https://arxiv.org/abs/2105.04565}{{\tt 2105.04565}}].

\bibitem{Hook:2025pbn}
A.~Hook, J.~Huang and M.~Shalaby, \emph{{No Cosmological Constraints on Dark Photon Dark Matter from Resonant Conversion: Impact of Nonlinear Plasma Dynamics}}, \href{http://dx.doi.org/10.1103/98cx-7t43}{\emph{Phys. Rev. Lett.} {\bf 137} (2026) 071004}, [\href{https://arxiv.org/abs/2510.13956}{{\tt 2510.13956}}].

\bibitem{DeRocco:2020xdt}
W.~DeRocco, P.~W. Graham and S.~Rajendran, \emph{{Exploring the robustness of stellar cooling constraints on light particles}}, \href{http://dx.doi.org/10.1103/PhysRevD.102.075015}{\emph{Phys. Rev. D} {\bf 102} (2020) 075015}, [\href{https://arxiv.org/abs/2006.15112}{{\tt 2006.15112}}].

\bibitem{Raffelt:1996wa}
G.~G. Raffelt, \emph{{Stars as laboratories for fundamental physics}: {The astrophysics of neutrinos, axions, and other weakly interacting particles}}.
\newblock University of Chicago Press, 1996.

\bibitem{Moskalenko:2007ak}
I.~V. Moskalenko and L.~L. Wai, \emph{{Dark matter burners}}, \href{http://dx.doi.org/10.1086/516708}{\emph{Astrophys. J. Lett.} {\bf 659} (2007) L29--L32}, [\href{https://arxiv.org/abs/astro-ph/0702654}{{\tt astro-ph/0702654}}].

\bibitem{Spolyar:2007qv}
D.~Spolyar, K.~Freese and P.~Gondolo, \emph{{Dark matter and the first stars: a new phase of stellar evolution}}, \href{http://dx.doi.org/10.1103/PhysRevLett.100.051101}{\emph{Phys. Rev. Lett.} {\bf 100} (2008) 051101}, [\href{https://arxiv.org/abs/0705.0521}{{\tt 0705.0521}}].

\bibitem{Scott:2008ns}
P.~Scott, M.~Fairbairn and J.~Edsjo, \emph{{Dark stars at the Galactic centre - the main sequence}}, \href{http://dx.doi.org/10.1111/j.1365-2966.2008.14282.x}{\emph{Mon. Not. Roy. Astron. Soc.} {\bf 394} (2009) 82}, [\href{https://arxiv.org/abs/0809.1871}{{\tt 0809.1871}}].

\bibitem{Baryakhtar:2017dbj}
M.~Baryakhtar, J.~Bramante, S.~W. Li, T.~Linden and N.~Raj, \emph{{Dark Kinetic Heating of Neutron Stars and An Infrared Window On WIMPs, SIMPs, and Pure Higgsinos}}, \href{http://dx.doi.org/10.1103/PhysRevLett.119.131801}{\emph{Phys. Rev. Lett.} {\bf 119} (2017) 131801}, [\href{https://arxiv.org/abs/1704.01577}{{\tt 1704.01577}}].

\bibitem{Lopes:2021jcy}
J.~Lopes and I.~Lopes, \emph{{Dark matter capture and annihilation in stars: Impact on the red giant branch tip}}, \href{http://dx.doi.org/10.1051/0004-6361/202140750}{\emph{Astron. Astrophys.} {\bf 651} (2021) A101}, [\href{https://arxiv.org/abs/2107.13885}{{\tt 2107.13885}}].

\bibitem{Ganguly:2025ffb}
S.~Ganguly, M.~He, C.~S. Shin, O.~Straniero and S.~Yun, \emph{{Probing heavy dark matter in red giants}}, \href{http://dx.doi.org/10.1103/x43m-y414}{\emph{Phys. Rev. D} {\bf 113} (2026) 075038}, [\href{https://arxiv.org/abs/2509.03388}{{\tt 2509.03388}}].

\bibitem{Riess:2021jrx}
A.~G. Riess et~al., \emph{{A Comprehensive Measurement of the Local Value of the Hubble Constant with 1 km s$^{-1}$ Mpc$^{-1}$ Uncertainty from the Hubble Space Telescope and the SH0ES Team}}, \href{http://dx.doi.org/10.3847/2041-8213/ac5c5b}{\emph{Astrophys. J. Lett.} {\bf 934} (2022) L7}, [\href{https://arxiv.org/abs/2112.04510}{{\tt 2112.04510}}].

\bibitem{Ripepi:2022yad}
V.~Ripepi, G.~Catanzaro, G.~Clementini, G.~De~Somma, R.~Drimmel, S.~Leccia et~al., \emph{{Classical Cepheid period-Wesenheit-metallicity relation in the Gaia bands}}, \href{http://dx.doi.org/10.1051/0004-6361/202142649}{\emph{Astron. Astrophys.} {\bf 659} (2022) A167}, [\href{https://arxiv.org/abs/2201.01126}{{\tt 2201.01126}}].

\bibitem{breuval2022improved}
L.~Breuval, A.~G. Riess, P.~Kervella, R.~I. Anderson and M.~Romaniello, \emph{{An improved calibration of the wavelength dependence of metallicity on the cepheid Leavitt Law}}, \href{http://dx.doi.org/10.3847/1538-4357/ac97e2}{\emph{Astrophys. J.} {\bf 939} (2022) 89}, [\href{https://arxiv.org/abs/2205.06280}{{\tt 2205.06280}}].

\bibitem{Zhevakin:1963dz}
S.~A. Zhevakin, \emph{{Physical basis of the pulsation theory of variable stars}}, \href{http://dx.doi.org/10.1146/annurev.aa.01.090163.002055}{\emph{Ann. Rev. Astron. Astrophys.} {\bf 1} (1963) 367--400}.

\bibitem{Catelan:2015}
M.~Catelan and H.~A. Smith, \emph{{Pulsating Stars}}.
\newblock John Wiley \& Sons, Ltd, 2015, \href{http://dx.doi.org/10.1002/9783527655182}{10.1002/9783527655182}.

\bibitem{Friedland:2012hj}
A.~Friedland, M.~Giannotti and M.~Wise, \emph{{Constraining the Axion-Photon Coupling with Massive Stars}}, \href{http://dx.doi.org/10.1103/PhysRevLett.110.061101}{\emph{Phys. Rev. Lett.} {\bf 110} (2013) 061101}, [\href{https://arxiv.org/abs/1210.1271}{{\tt 1210.1271}}].

\bibitem{Anderson:2024sfq}
K.~Anderson, T.~C. Gehrman, P.~Sandick, K.~Sinha, E.~Walsh and T.~Xu, \emph{{Blue loops, Cepheids, and forays into axions}}, \href{http://dx.doi.org/10.1088/1475-7516/2025/04/083}{\emph{JCAP} {\bf 04} (2025) 083}, [\href{https://arxiv.org/abs/2412.03652}{{\tt 2412.03652}}].

\bibitem{Croon:2025aof}
D.~Croon, T.~Linden and J.~Sakstein, \emph{{Dark matter silences Cepheids in the Galactic Center}}, \href{http://dx.doi.org/10.1103/pbgr-66b9}{\emph{Phys. Rev. D} {\bf 113} (2026) 043003}, [\href{https://arxiv.org/abs/2510.02641}{{\tt 2510.02641}}].

\bibitem{An:2023wij}
H.~An, X.~Chen, S.~Ge, J.~Liu and Y.~Luo, \emph{{Searching for ultralight dark matter conversion in solar corona using Low Frequency Array data}}, \href{http://dx.doi.org/10.1038/s41467-024-45033-4}{\emph{Nature Commun.} {\bf 15} (2024) 915}, [\href{https://arxiv.org/abs/2301.03622}{{\tt 2301.03622}}].

\bibitem{Gondolo:1999ef}
P.~Gondolo and J.~Silk, \emph{{Dark matter annihilation at the galactic center}}, \href{http://dx.doi.org/10.1103/PhysRevLett.83.1719}{\emph{Phys. Rev. Lett.} {\bf 83} (1999) 1719--1722}, [\href{https://arxiv.org/abs/astro-ph/9906391}{{\tt astro-ph/9906391}}].

\bibitem{Ullio:2001fb}
P.~Ullio, H.~Zhao and M.~Kamionkowski, \emph{{A Dark matter spike at the galactic center?}}, \href{http://dx.doi.org/10.1103/PhysRevD.64.043504}{\emph{Phys. Rev. D} {\bf 64} (2001) 043504}, [\href{https://arxiv.org/abs/astro-ph/0101481}{{\tt astro-ph/0101481}}].

\bibitem{matsunaga2011three}
N.~Matsunaga, T.~Kawadu, S.~Nishiyama, T.~Nagayama, N.~Kobayashi, M.~Tamura et~al., \emph{{Three classical Cepheid variable stars in the nuclear bulge of the Milky Way}}, \href{http://dx.doi.org/10.1038/nature10359}{\emph{Nature} {\bf 477} (2011) 188--190}, [\href{https://arxiv.org/abs/1111.6359}{{\tt 1111.6359}}].

\bibitem{matsunaga2015kinematics}
N.~Matsunaga, K.~Fukue, R.~Yamamoto, N.~Kobayashi, L.~Inno, K.~Genovali et~al., \emph{{Kinematics of Classical Cepheids in the Nuclear Stellar Disk}}, \href{http://dx.doi.org/10.1088/0004-637X/799/1/46}{\emph{Astrophys. J.} {\bf 799} (2015) 46}, [\href{https://arxiv.org/abs/1411.3789}{{\tt 1411.3789}}].

\bibitem{Zasowski:2025gki}
G.~Zasowski et~al., \emph{{Roman Observations Time Allocation Committee: Final Report and Recommendations}},  tech. rep., Roman Observations Time Allocation Committee, NASA, 4, 2025.

\bibitem{braga2018rr}
V.~F. Braga, P.~B. Stetson, G.~Bono, M.~Dall'Ora, I.~Ferraro, G.~Fiorentino et~al., \emph{{On the RR Lyrae Stars in Globulars. V. The Complete Near-infrared (JHK$_s$) Census of $\omega$ Centauri RR Lyrae Variables}}, \href{http://dx.doi.org/10.3847/1538-3881/aaadab}{\emph{Astron. J.} {\bf 155} (2018) 137}, [\href{https://arxiv.org/abs/1802.03578}{{\tt 1802.03578}}].

\bibitem{Bekki:2003qw}
K.~Bekki and K.~C. Freeman, \emph{{Formation of omega Centauri from an ancient nucleated dwarf galaxy in the young Galactic disc}}, \href{http://dx.doi.org/10.1046/j.1365-2966.2003.07275.x}{\emph{Mon. Not. Roy. Astron. Soc.} {\bf 346} (2003) L11}, [\href{https://arxiv.org/abs/astro-ph/0310348}{{\tt astro-ph/0310348}}].

\bibitem{Pfeffer_2021}
J.~Pfeffer, C.~Lardo, N.~Bastian, S.~Saracino and S.~Kamann, \emph{{The accreted nuclear clusters of the Milky Way}}, \href{http://dx.doi.org/10.1093/mnras/staa3407}{\emph{Mon. Not. Roy. Astron. Soc.} {\bf 500} (2021) 2514--2524}, [\href{https://arxiv.org/abs/2011.02042}{{\tt 2011.02042}}].

\bibitem{Evans:2021bsh}
A.~J. Evans, L.~E. Strigari and P.~Zivick, \emph{{Dark and luminous mass components of Omega Centauri from stellar kinematics}}, \href{http://dx.doi.org/10.1093/mnras/stac261}{\emph{Mon. Not. Roy. Astron. Soc.} {\bf 511} (2022) 4251--4264}, [\href{https://arxiv.org/abs/2109.10998}{{\tt 2109.10998}}].

\bibitem{Banares-Hernandez:2015kft}
A.~Ba{\~n}ares-Hern{\'a}ndez, F.~Calore, J.~M. Camalich and J.~I. Read, \emph{{New constraints on the central mass contents of Omega Centauri from combined stellar kinematics and pulsar timing}}, \href{http://dx.doi.org/10.1051/0004-6361/202451763}{\emph{Astron. Astrophys.} {\bf 693} (2025) A104}, [\href{https://arxiv.org/abs/2408.00939}{{\tt 2408.00939}}].

\bibitem{paxton2011modules}
B.~Paxton, L.~Bildsten, A.~Dotter, F.~Herwig, P.~Lesaffre and F.~Timmes, \emph{{Modules for experiments in stellar astrophysics (MESA)}}, \href{http://dx.doi.org/10.1088/0067-0049/192/1/3}{\emph{Astrophys. J. Suppl.} {\bf 192} (2011) 3}, [\href{https://arxiv.org/abs/1009.1622}{{\tt 1009.1622}}].

\bibitem{paxton2013modules}
B.~Paxton, M.~Cantiello, P.~Arras, L.~Bildsten, E.~F. Brown, A.~Dotter et~al., \emph{{Modules for experiments in stellar astrophysics (MESA): planets, oscillations, rotation, and massive stars}}, \href{http://dx.doi.org/10.1088/0067-0049/208/1/4}{\emph{Astrophys. J. Suppl.} {\bf 208} (2013) 4}, [\href{https://arxiv.org/abs/1301.0319}{{\tt 1301.0319}}].

\bibitem{paxton2015modules}
B.~Paxton, P.~Marchant, J.~Schwab, E.~B. Bauer, L.~Bildsten, M.~Cantiello et~al., \emph{{Modules for Experiments in Stellar Astrophysics (MESA): binaries, pulsations, and explosions}}, \href{http://dx.doi.org/10.1088/0067-0049/220/1/15}{\emph{Astrophys. J. Suppl.} {\bf 220} (2015) 15}, [\href{https://arxiv.org/abs/1506.03146}{{\tt 1506.03146}}].

\bibitem{Paxton:2017eie}
B.~Paxton et~al., \emph{{Modules for Experiments in Stellar Astrophysics (MESA): Convective Boundaries, Element Diffusion, and Massive Star Explosions}}, \href{http://dx.doi.org/10.3847/1538-4365/aaa5a8}{\emph{Astrophys. J. Suppl.} {\bf 234} (2018) 34}, [\href{https://arxiv.org/abs/1710.08424}{{\tt 1710.08424}}].

\bibitem{paxton2019modules}
B.~Paxton, R.~Smolec, J.~Schwab, A.~Gautschy, L.~Bildsten, M.~Cantiello et~al., \emph{{Modules for experiments in stellar astrophysics (MESA): pulsating variable stars, rotation, convective boundaries, and energy conservation}}, \href{http://dx.doi.org/10.3847/1538-4365/ab2241}{\emph{Astrophys. J. Suppl.} {\bf 243} (2019) 10}, [\href{https://arxiv.org/abs/1903.01426}{{\tt 1903.01426}}].

\bibitem{MESA:2022zpy}
{\scshape MESA} collaboration, A.~S. Jermyn et~al., \emph{{Modules for Experiments in Stellar Astrophysics (MESA): Time-dependent Convection, Energy Conservation, Automatic Differentiation, and Infrastructure}}, \href{http://dx.doi.org/10.3847/1538-4365/acae8d}{\emph{Astrophys. J. Suppl.} {\bf 265} (2023) 15}, [\href{https://arxiv.org/abs/2208.03651}{{\tt 2208.03651}}].

\bibitem{farag2026self}
E.~Farag, E.~P. Bellinger, P.~Mocz, S.~Kalici, R.~Smolec, S.~Kanbur et~al., \emph{{Self-consistent Nonlinear Classical Cepheid Pulsations during Stellar Evolution with MESA}}, \href{http://dx.doi.org/10.3847/1538-4357/ae4de4}{\emph{Astrophys. J.} {\bf 1002} (2026) 172}, [\href{https://arxiv.org/abs/2603.15766}{{\tt 2603.15766}}].

\bibitem{Fabbrichesi:2020wbt}
M.~Fabbrichesi, E.~Gabrielli and G.~Lanfranchi, \emph{{The Physics of the Dark Photon: A Primer}}.
\newblock SpringerBriefs in Physics. Springer, 2021, \href{http://dx.doi.org/10.1007/978-3-030-62519-1}{10.1007/978-3-030-62519-1}.

\bibitem{Brahma:2023zcw}
N.~Brahma, A.~Berlin and K.~Schutz, \emph{{Photon-dark photon conversion with multiple level crossings}}, \href{http://dx.doi.org/10.1103/PhysRevD.108.095045}{\emph{Phys. Rev. D} {\bf 108} (2023) 095045}, [\href{https://arxiv.org/abs/2308.08586}{{\tt 2308.08586}}].

\bibitem{An:2020jmf}
H.~An, F.~P. Huang, J.~Liu and W.~Xue, \emph{{Radio-frequency Dark Photon Dark Matter across the Sun}}, \href{http://dx.doi.org/10.1103/PhysRevLett.126.181102}{\emph{Phys. Rev. Lett.} {\bf 126} (2021) 181102}, [\href{https://arxiv.org/abs/2010.15836}{{\tt 2010.15836}}].

\bibitem{Leane:2022hkk}
R.~K. Leane and J.~Smirnov, \emph{{Floating dark matter in celestial bodies}}, \href{http://dx.doi.org/10.1088/1475-7516/2023/10/057}{\emph{JCAP} {\bf 10} (2023) 057}, [\href{https://arxiv.org/abs/2209.09834}{{\tt 2209.09834}}].

\bibitem{Cox_1980}
J.~P. Cox, \emph{{Theory of Stellar Pulsation}}.
\newblock Princeton University Press, 1980.

\bibitem{An:2013yua}
H.~An, M.~Pospelov and J.~Pradler, \emph{{Dark Matter Detectors as Dark Photon Helioscopes}}, \href{http://dx.doi.org/10.1103/PhysRevLett.111.041302}{\emph{Phys. Rev. Lett.} {\bf 111} (2013) 041302}, [\href{https://arxiv.org/abs/1304.3461}{{\tt 1304.3461}}].

\bibitem{Shen:2023kkm}
Z.-Q. Shen, G.-W. Yuan, C.-Z. Jiang, Y.-L.~S. Tsai, Q.~Yuan and Y.-Z. Fan, \emph{{Exploring dark matter spike distribution around the Galactic centre with stellar orbits}}, \href{http://dx.doi.org/10.1093/mnras/stad3282}{\emph{Mon. Not. Roy. Astron. Soc.} {\bf 527} (2023) 3196--3207}, [\href{https://arxiv.org/abs/2303.09284}{{\tt 2303.09284}}].

\bibitem{chen2018extinction}
X.~Chen, S.~Wang, L.~Deng and R.~de~Grijs, \emph{{An Extremely Low Mid-infrared Extinction Law toward the Galactic Center and 4\% Distance Precision to 55 Classical Cepheids}}, \href{http://dx.doi.org/10.3847/1538-4357/aabfbc}{\emph{Astrophys. J.} {\bf 859} (2018) 137}, [\href{https://arxiv.org/abs/1804.06807}{{\tt 1804.06807}}].

\bibitem{skowron2019map}
D.~M. Skowron, J.~Skowron, P.~Mr{\'o}z, A.~Udalski, P.~Pietrukowicz, I.~Soszy{\'n}ski et~al., \emph{{A three-dimensional map of the Milky Way using classical Cepheid variable stars}}, \href{http://dx.doi.org/10.1126/science.aau3181}{\emph{Science} {\bf 365} (2019) 478--482}, [\href{https://arxiv.org/abs/1806.10653}{{\tt 1806.10653}}].

\bibitem{dekany2019darkness}
I.~D{\'e}k{\'a}ny, G.~Hajdu, E.~K. Grebel and M.~Catelan, \emph{{Into the Darkness: Classical and Type II Cepheids in the Zona Galactica Incognita}}, \href{http://dx.doi.org/10.3847/1538-4357/ab3b60}{\emph{Astrophys. J.} {\bf 883} (2019) 58}, [\href{https://arxiv.org/abs/1908.08290}{{\tt 1908.08290}}].

\bibitem{skowron2025distances}
D.~M. Skowron, R.~Drimmel, S.~Khanna, A.~Spagna, E.~Poggio and P.~Ramos, \emph{{The Milky Way as Seen by Classical Cepheids. I. Distances Based on Mid-infrared Photometry}}, \href{http://dx.doi.org/10.3847/1538-4365/adc3f3}{\emph{Astrophys. J. Suppl.} {\bf 278} (2025) 57}, [\href{https://arxiv.org/abs/2406.09113}{{\tt 2406.09113}}].

\bibitem{wang2025milky}
H.~Wang and X.~Chen, \emph{{Milky Way Classical Cepheid Distances from Calibrated Infrared Period--Luminosity--Metallicity Relations}}, {\emph{Astrophys. J.} {\bf 981} (2025) 179}, [\href{https://arxiv.org/abs/2410.10747}{{\tt 2410.10747}}].

\bibitem{Zhao:1995cp}
H.~Zhao, \emph{{Analytical models for galactic nuclei}}, \href{http://dx.doi.org/10.1093/mnras/278.2.488}{\emph{Mon. Not. Roy. Astron. Soc.} {\bf 278} (1996) 488--496}, [\href{https://arxiv.org/abs/astro-ph/9509122}{{\tt astro-ph/9509122}}].

\bibitem{Navarro:1996gj}
J.~F. Navarro, C.~S. Frenk and S.~D.~M. White, \emph{{A Universal density profile from hierarchical clustering}}, \href{http://dx.doi.org/10.1086/304888}{\emph{Astrophys. J.} {\bf 490} (1997) 493--508}, [\href{https://arxiv.org/abs/astro-ph/9611107}{{\tt astro-ph/9611107}}].

\bibitem{ou2024dark}
X.~Ou, A.-C. Eilers, L.~Necib and A.~Frebel, \emph{{The dark matter profile of the Milky Way inferred from its circular velocity curve}}, \href{http://dx.doi.org/10.1093/mnras/stae034}{\emph{Mon. Not. Roy. Astron. Soc.} {\bf 528} (2024) 693--710}, [\href{https://arxiv.org/abs/2303.12838}{{\tt 2303.12838}}].

\bibitem{Feng2025TheRC}
Q.-K. Feng, Y.~Huang, H.-W. Zhang and J.-F. Liu, \emph{{The rotation curve of the Milky Way measured by Classical Cepheids from Gaia DR3}}, \href{http://dx.doi.org/10.1093/mnras/stag011}{\emph{Mon. Not. Roy. Astron. Soc.} {\bf 546} (2026) stag011}, [\href{https://arxiv.org/abs/2512.21780}{{\tt 2512.21780}}].

\bibitem{wang:2022milky}
J.~Wang, F.~Hammer and Y.~Yang, \emph{{Milky Way total mass derived by rotation curve and globular cluster kinematics from Gaia EDR3}}, \href{http://dx.doi.org/10.1093/mnras/stab3258}{\emph{Mon. Not. Roy. Astron. Soc.} {\bf 510} (2022) 2242--2260}, [\href{https://arxiv.org/abs/2111.09324}{{\tt 2111.09324}}].

\bibitem{cautun:2020milky}
M.~Cautun, A.~Benitez-Llambay, A.~J. Deason, C.~S. Frenk, A.~Fattahi, F.~A. G{\'o}mez et~al., \emph{{The Milky Way total mass profile as inferred from Gaia DR2}}, \href{http://dx.doi.org/10.1093/mnras/staa1017}{\emph{Mon. Not. Roy. Astron. Soc.} {\bf 494} (2020) 4291--4313}, [\href{https://arxiv.org/abs/1911.04557}{{\tt 1911.04557}}].

\bibitem{Bertone:2024wbn}
G.~Bertone, A.~R. A.~C. Wierda, D.~Gaggero, B.~J. Kavanagh, M.~Volonteri and N.~Yoshida, \emph{{Toward a realistic description of dark matter overdensities around black holes}}, \href{http://dx.doi.org/10.1103/5nnf-8fz9}{\emph{Phys. Rev. D} {\bf 112} (2025) 043537}, [\href{https://arxiv.org/abs/2404.08731}{{\tt 2404.08731}}].

\bibitem{Lacroix:2018zmg}
T.~Lacroix, \emph{{Dynamical constraints on a dark matter spike at the Galactic Centre from stellar orbits}}, \href{http://dx.doi.org/10.1051/0004-6361/201832652}{\emph{Astron. Astrophys.} {\bf 619} (2018) A46}, [\href{https://arxiv.org/abs/1801.01308}{{\tt 1801.01308}}].

\bibitem{matsunaga2013cepheids}
N.~Matsunaga, M.~W. Feast, T.~Kawadu, S.~Nishiyama, T.~Nagayama, T.~Nagata et~al., \emph{{Cepheids and other short-period variables near the Galactic Centre}}, \href{http://dx.doi.org/10.1093/mnras/sts343}{\emph{Mon. Not. Roy. Astron. Soc.} {\bf 429} (2013) 385--397}, [\href{https://arxiv.org/abs/1211.0151}{{\tt 1211.0151}}].

\bibitem{matsunaga2016lack}
N.~Matsunaga, M.~W. Feast, G.~Bono, N.~Kobayashi, L.~Inno, T.~Nagayama et~al., \emph{{A lack of classical Cepheids in the inner part of the Galactic disc}}, \href{http://dx.doi.org/10.1093/mnras/stw1548}{\emph{Mon. Not. Roy. Astron. Soc.} {\bf 462} (2016) 414--420}, [\href{https://arxiv.org/abs/1606.07943}{{\tt 1606.07943}}].

\bibitem{Matsunaga2009ANS}
N.~Matsunaga, T.~Kawadu, S.~Nishiyama, T.~Nagayama, H.~Hatano, M.~Tamura et~al., \emph{{A near-infrared survey of Miras and the distance to the Galactic Centre}}, \href{http://dx.doi.org/10.1111/j.1365-2966.2009.15393.x}{\emph{Mon. Not. Roy. Astron. Soc.} {\bf 399} (2009) 1709--1729}, [\href{https://arxiv.org/abs/0907.2761}{{\tt 0907.2761}}].

\bibitem{Brown:2019whs}
A.~M. Brown, R.~Massey, T.~Lacroix, L.~E. Strigari, A.~Fattahi and C.~B{\oe}hm, \emph{{The glow of annihilating dark matter in Omega Centauri}},  \href{https://arxiv.org/abs/1907.08564}{{\tt 1907.08564}}.

\bibitem{braga2016rr}
V.~F. Braga, P.~B. Stetson, G.~Bono, M.~Dall'Ora, I.~Ferraro, G.~Fiorentino et~al., \emph{{On the RR Lyrae Stars in Globulars. IV. $\omega$ Centauri Optical UBVRI Photometry}}, \href{http://dx.doi.org/10.3847/0004-6256/152/6/170}{\emph{Astron. J.} {\bf 152} (2016) 170}, [\href{https://arxiv.org/abs/1609.04916}{{\tt 1609.04916}}].

\bibitem{Harris2010ANC}
W.~E. Harris, \emph{{A New Catalog of Globular Clusters in the Milky Way}},  \href{https://arxiv.org/abs/1012.3224}{{\tt 1012.3224}}.

\bibitem{Noyola:2008kt}
E.~Noyola, K.~Gebhardt and M.~Bergmann, \emph{{Gemini and Hubble Space Telescope Evidence for an Intermediate Mass Black Hole in omega Centauri}}, \href{http://dx.doi.org/10.1086/529002}{\emph{Astrophys. J.} {\bf 676} (2008) 1008}, [\href{https://arxiv.org/abs/0801.2782}{{\tt 0801.2782}}].

\bibitem{haberle:2024fast}
M.~H{\"a}berle, N.~Neumayer, A.~Seth, A.~Bellini, M.~Libralato, H.~Baumgardt et~al., \emph{{Fast-moving stars around an intermediate-mass black hole in $\omega$ Centauri}}, \href{http://dx.doi.org/10.1038/s41586-024-07511-z}{\emph{Nature} {\bf 631} (2024) 285--288}, [\href{https://arxiv.org/abs/2405.06015}{{\tt 2405.06015}}].

\bibitem{tuairisg2003triffid}
S.~O. Tuairisg, R.~F. Butler, A.~Shearer, R.~M. Redfern, D.~Butler and A.~Penny, \emph{{TRIFFID observations of the cores of the three globular clusters M15, M92 and NGC 6712}}, \href{http://dx.doi.org/10.1046/j.1365-8711.2003.07021.x}{\emph{Mon. Not. Roy. Astron. Soc.} {\bf 345} (2003) 960--980}.

\bibitem{bhardwaj2021optical}
A.~Bhardwaj, M.~Rejkuba, G.~C. Sloan, M.~Marconi and S.-C. Yang, \emph{{Optical and near-infrared pulsation properties of RR Lyrae and Population II Cepheid variables in the Messier 15 globular cluster}}, \href{http://dx.doi.org/10.3847/1538-4357/ac551c}{\emph{Astrophys. J.} {\bf 922} (2021) 20}, [\href{https://arxiv.org/abs/2108.11388}{{\tt 2108.11388}}].

\bibitem{den2014central}
M.~den Brok, G.~van~de Ven, R.~van~den Bosch and L.~Watkins, \emph{{The central mass and mass-to-light profile of the Galactic globular cluster M15}}, \href{http://dx.doi.org/10.1093/mnras/stt2221}{\emph{Mon. Not. Roy. Astron. Soc.} {\bf 438} (2014) 487--493}, [\href{https://arxiv.org/abs/1311.3303}{{\tt 1311.3303}}].

\bibitem{Vitral:2022apu}
E.~Vitral, K.~Kremer, M.~Libralato, G.~A. Mamon and A.~Bellini, \emph{{Stellar graveyards: clustering of compact objects in globular clusters NGC~3201 and NGC~6397}}, \href{http://dx.doi.org/10.1093/mnras/stac1337}{\emph{Mon. Not. Roy. Astron. Soc.} {\bf 514} (2022) 806--825}, [\href{https://arxiv.org/abs/2202.01599}{{\tt 2202.01599}}].

\bibitem{janz2015elevated}
J.~Janz, D.~A. Forbes, M.~A. Norris, J.~Strader, S.~J. Penny, M.~Fagioli et~al., \emph{{How elevated is the dynamical-to-stellar mass ratio of the ultracompact dwarf S999?}}, \href{http://dx.doi.org/10.1093/mnras/stv389}{\emph{Mon. Not. Roy. Astron. Soc.} {\bf 449} (2015) 1716--1730}, [\href{https://arxiv.org/abs/1502.06598}{{\tt 1502.06598}}].

\bibitem{dumont2022population}
A.~Dumont, A.~C. Seth, J.~Strader, K.~Voggel, D.~J. Sand, A.~K. Hughes et~al., \emph{{A population of luminous globular clusters and stripped nuclei with elevated mass to light ratios around NGC 5128}}, {\emph{Astrophys. J.} {\bf 929} (2022) 147}, [\href{https://arxiv.org/abs/2112.04504}{{\tt 2112.04504}}].

\bibitem{wang2023evolutionary}
K.~Wang, E.~W. Peng, C.~Liu, J.~C. Mihos, P.~C{\^o}t{\'e}, L.~Ferrarese et~al., \emph{{An evolutionary continuum from nucleated dwarf galaxies to star clusters}}, \href{http://dx.doi.org/10.1038/s41586-023-06650-z}{\emph{Nature} {\bf 623} (2023) 296--300}, [\href{https://arxiv.org/abs/2311.05448}{{\tt 2311.05448}}].

\bibitem{Eggemeier:2019jsu}
B.~Eggemeier and J.~C. Niemeyer, \emph{{Formation and mass growth of axion stars in axion miniclusters}}, \href{http://dx.doi.org/10.1103/PhysRevD.100.063528}{\emph{Phys. Rev. D} {\bf 100} (2019) 063528}, [\href{https://arxiv.org/abs/1906.01348}{{\tt 1906.01348}}].

\bibitem{Gorghetto:2022sue}
M.~Gorghetto, E.~Hardy, J.~March-Russell, N.~Song and S.~M. West, \emph{{Dark photon stars: formation and role as dark matter substructure}}, \href{http://dx.doi.org/10.1088/1475-7516/2022/08/018}{\emph{JCAP} {\bf 08} (2022) 018}, [\href{https://arxiv.org/abs/2203.10100}{{\tt 2203.10100}}].

\bibitem{Budker:2023sex}
D.~Budker, J.~Eby, M.~Gorghetto, M.~Jiang and G.~Perez, \emph{{A generic formation mechanism of ultralight dark matter solar halos}}, \href{http://dx.doi.org/10.1088/1475-7516/2023/12/021}{\emph{JCAP} {\bf 12} (2023) 021}, [\href{https://arxiv.org/abs/2306.12477}{{\tt 2306.12477}}].

\bibitem{Fritz:2014}
T.~K. Fritz, S.~Chatzopoulos, O.~Gerhard, S.~Gillessen, R.~Genzel, O.~Pfuhl et~al., \emph{{The Nuclear Cluster of the Milky Way: Total Mass and Luminosity}}, \href{http://dx.doi.org/10.3847/0004-637X/821/1/44}{\emph{Astrophys. J.} {\bf 821} (2016) 44}, [\href{https://arxiv.org/abs/1406.7568}{{\tt 1406.7568}}].

\bibitem{feldmeier2025spectroscopic}
A.~Feldmeier-Krause, N.~Neumayer, A.~Seth, G.~Van De~Ven, M.~Hilker, M.~Kissler-Patig et~al., \emph{{A spectroscopic map of the Galactic centre: Observations and resolved stars}}, \href{http://dx.doi.org/10.1051/0004-6361/202453414}{\emph{Astron. Astrophys.} {\bf 696} (2025) A213}, [\href{https://arxiv.org/abs/2503.11856}{{\tt 2503.11856}}].

\bibitem{Marconi_2015}
M.~Marconi, G.~Coppola, G.~Bono, V.~Braga, A.~Pietrinferni, R.~Buonanno et~al., \emph{{On a New Theoretical Framework for RR Lyrae Stars. I. The Metallicity Dependence}}, \href{http://dx.doi.org/10.1088/0004-637X/808/1/50}{\emph{Astrophys. J.} {\bf 808} (2015) 50}, [\href{https://arxiv.org/abs/1505.02531}{{\tt 1505.02531}}].

\bibitem{Smolec_2016}
R.~Smolec, \emph{{Survey of non-linear hydrodynamic models of type-II Cepheids}}, \href{http://dx.doi.org/10.1093/mnras/stv2868}{\emph{Mon. Not. Roy. Astron. Soc.} {\bf 456} (2016) 3475--3493}, [\href{https://arxiv.org/abs/1512.01550}{{\tt 1512.01550}}].

\bibitem{Das_2021}
S.~Das, S.~M. Kanbur, R.~Smolec, A.~Bhardwaj, H.~P. Singh and M.~Rejkuba, \emph{{A theoretical framework for BL Her stars -- I. Effect of metallicity and convection parameters on period--luminosity and period--radius relations}}, \href{http://dx.doi.org/10.1093/mnras/staa3694}{\emph{Mon. Not. Roy. Astron. Soc.} {\bf 501} (2021) 875--891}, [\href{https://arxiv.org/abs/2011.11626}{{\tt 2011.11626}}].

\bibitem{Cowan:2010js}
G.~Cowan, K.~Cranmer, E.~Gross and O.~Vitells, \emph{{Asymptotic formulae for likelihood-based tests of new physics}}, \href{http://dx.doi.org/10.1140/epjc/s10052-011-1554-0}{\emph{Eur. Phys. J. C} {\bf 71} (2011) 1554}, [\href{https://arxiv.org/abs/1007.1727}{{\tt 1007.1727}}].

\bibitem{Fan_2022_QC}
X.~Fan, G.~Gabrielse, P.~W. Graham, R.~Harnik, T.~G. Myers, H.~Ramani et~al., \emph{{One-Electron Quantum Cyclotron as a Milli-eV Dark-Photon Detector}}, \href{http://dx.doi.org/10.1103/PhysRevLett.129.261801}{\emph{Phys. Rev. Lett.} {\bf 129} (2022) 261801}, [\href{https://arxiv.org/abs/2208.06519}{{\tt 2208.06519}}].

\bibitem{OHare_AxionLimits}
C.~A.~J. O'Hare, ``{cajohare/AxionLimits: AxionLimits}.'' \url{https://github.com/cajohare/AxionLimits}.

\bibitem{Knirck:2018ojz}
S.~Knirck, T.~Yamazaki, Y.~Okesaku, S.~Asai, T.~Idehara and T.~Inada, \emph{{First results from a hidden photon dark matter search in the meV sector using a plane-parabolic mirror system}}, \href{http://dx.doi.org/10.1088/1475-7516/2018/11/031}{\emph{JCAP} {\bf 11} (2018) 031}, [\href{https://arxiv.org/abs/1806.05120}{{\tt 1806.05120}}].

\bibitem{Tomita:2020usq}
N.~Tomita, S.~Oguri, Y.~Inoue, M.~Minowa, T.~Nagasaki, J.~Suzuki et~al., \emph{{Search for hidden-photon cold dark matter using a K-band cryogenic receiver}}, \href{http://dx.doi.org/10.1088/1475-7516/2020/09/012}{\emph{JCAP} {\bf 09} (2020) 012}, [\href{https://arxiv.org/abs/2006.02828}{{\tt 2006.02828}}].

\bibitem{Bellini2009RadialDO}
A.~Bellini, G.~Piotto, L.~R. Bedin, I.~R. King, J.~M. Anderson, A.~P. Milone et~al., \emph{{Radial distribution of the multiple stellar populations in $\omega$ Centauri}}, \href{http://dx.doi.org/10.1051/0004-6361/200912757}{\emph{Astron. Astrophys.} {\bf 507} (2009) 1393--1408}, [\href{https://arxiv.org/abs/0909.4785}{{\tt 0909.4785}}].

\bibitem{Marino:2011ms}
A.~F. Marino et~al., \emph{{Sodium-oxygen anticorrelation and neutron capture elements in Omega Centauri stellar populations}}, \href{http://dx.doi.org/10.1088/0004-637X/731/1/64}{\emph{Astrophys. J.} {\bf 731} (2011) 64}, [\href{https://arxiv.org/abs/1102.1653}{{\tt 1102.1653}}].

\bibitem{Bellini2017TheSH}
A.~Bellini, A.~P. Milone, J.~M. Anderson, A.~F. Marino, G.~Piotto, R.~P. van~der Marel et~al., \emph{{The State-of-the-art HST Astro-photometric Analysis of the Core of $\omega$ Centauri. III. The Main Sequence's Multiple Populations Galore}}, \href{http://dx.doi.org/10.3847/1538-4357/aa7b7e}{\emph{Astrophys. J.} {\bf 844} (2017) }, [\href{https://arxiv.org/abs/1706.07063}{{\tt 1706.07063}}].

\bibitem{Chakraborty:2020vec}
S.~Chakraborty, T.~H. Jung, V.~Loladze, T.~Okui and K.~Tobioka, \emph{{Solar origin of the XENON1T excess without stellar cooling problems}}, \href{http://dx.doi.org/10.1103/PhysRevD.102.095029}{\emph{Phys. Rev. D} {\bf 102} (2020) 095029}, [\href{https://arxiv.org/abs/2008.10610}{{\tt 2008.10610}}].

\bibitem{smith2025virac2}
L.~C. Smith, P.~W. Lucas, S.~E. Koposov, C.~Gonzalez-Fernandez, J.~Alonso-Garc{\'\i}a, D.~Minniti et~al., \emph{{VIRAC2: NIR astrometry and time series photometry for 500M+ stars from the VVV and VVVX surveys}}, \href{http://dx.doi.org/10.1093/mnras/stae2797}{\emph{Mon. Not. Roy. Astron. Soc.} {\bf 536} (2025) 3707--3738}, [\href{https://arxiv.org/abs/2501.06295}{{\tt 2501.06295}}].

\bibitem{arranz2025galacticnucleus}
{\'A}.~Mart{\'\i}nez-Arranz, R.~Sch{\"o}del, H.~Bouy and F.~Nogueras-Lara, \emph{{GALACTICNUCLEUS: A high-angular-resolution JHKs imaging survey of the Galactic center - V. Toward the GNS second data release: Methodology and photometric and astrometric performance}}, \href{http://dx.doi.org/10.1051/0004-6361/202558290}{\emph{Astron. Astrophys.} {\bf 708} (2026) A58}, [\href{https://arxiv.org/abs/2510.11966}{{\tt 2510.11966}}].

\bibitem{von2025mid}
S.~D. Von~Fellenberg, J.~M. Michail, S.~P. Willner, B.~Seefeldt-Gail, T.~Roychowdhury, M.~Garcia~Marin et~al., \emph{{Mid-infrared extinction toward the Galactic center}}, \href{http://dx.doi.org/10.3847/1538-4357/ae182a}{\emph{Astrophys. J.} {\bf 995} (2025) 215}, [\href{https://arxiv.org/abs/2511.14850}{{\tt 2511.14850}}].

\bibitem{matsunaga2023metallicities}
N.~Matsunaga, D.~Taniguchi, S.~S. Elgueta, T.~Tsujimoto, J.~Baba, A.~McWilliam et~al., \emph{{Metallicities of classical Cepheids in the inner galactic disk}}, \href{http://dx.doi.org/10.3847/1538-4357/aced93}{\emph{Astrophys. J.} {\bf 954} (2023) 198}, [\href{https://arxiv.org/abs/2308.02853}{{\tt 2308.02853}}].

\bibitem{MOONSConsortium:2020yeg}
{\scshape MOONS Consortium} collaboration, M.~Cirasuolo et~al., \emph{{MOONS: The New Multi-Object Spectrograph for the VLT}}, \href{http://dx.doi.org/10.18727/0722-6691/5195}{\emph{ESO Messenger} {\bf 180} (2020) 10--17}, [\href{https://arxiv.org/abs/2009.00628}{{\tt 2009.00628}}].

\bibitem{Groenewegen2017t2pl}
M.~A.~T. Groenewegen and M.~I. Jurkovic, \emph{{The period-luminosity and period-radius relations of Type II and anomalous Cepheids in the Large and Small Magellanic Clouds}}, \href{http://dx.doi.org/10.1051/0004-6361/201730946}{\emph{Astron. Astrophys.} {\bf 604} (2017) A29}, [\href{https://arxiv.org/abs/1705.04487}{{\tt 1705.04487}}].

\bibitem{bailleul2026surface}
M.~C. Bailleul, N.~Nardetto, V.~Hocd{\'e}, P.~Kervella, W.~Gieren, J.~Storm et~al., \emph{{Surface brightness--colour relations of Milky Way and Magellanic Clouds classical Cepheids based on Gaia magnitudes}}, \href{http://dx.doi.org/10.1051/0004-6361/202557995}{\emph{Astron. Astrophys.} {\bf 706} (2026) A336}, [\href{https://arxiv.org/abs/2602.11994}{{\tt 2602.11994}}].

\bibitem{Wood2015ThePM}
P.~R. Wood, \emph{{The pulsation modes, masses and evolution of luminous red giants}}, \href{http://dx.doi.org/10.1093/mnras/stv289}{\emph{Mon. Not. Roy. Astron. Soc.} {\bf 448} (2015) 3829--3843}, [\href{https://arxiv.org/abs/1502.03137}{{\tt 1502.03137}}].

\bibitem{Houdek2015InteractionBC}
G.~Houdek and M.~A. Dupret, \emph{{Interaction Between Convection and Pulsation}}, \href{http://dx.doi.org/10.1007/lrsp-2015-8}{\emph{Living Rev. Sol. Phys.} {\bf 12} (2015) 1--88}, [\href{https://arxiv.org/abs/1601.03913}{{\tt 1601.03913}}].

\bibitem{Xiong2018TurbulentCA}
D.~R. Xiong, L.-C. Deng and C.-Y. Zhang, \emph{{Turbulent convection and pulsation stability of stars -- III. Non-adiabatic oscillations of red giants}}, \href{http://dx.doi.org/10.1093/mnras/sty2014}{\emph{Mon. Not. Roy. Astron. Soc.} (2018) }, [\href{https://arxiv.org/abs/1808.09620}{{\tt 1808.09620}}].

\bibitem{Whitelock:2008au}
P.~A. Whitelock, M.~W. Feast and F.~van Leeuwen, \emph{{AGB Variables and the Mira Period-Luminosity Relation}}, \href{http://dx.doi.org/10.1111/j.1365-2966.2008.13032.x}{\emph{Mon. Not. Roy. Astron. Soc.} {\bf 386} (2008) 313--323}, [\href{https://arxiv.org/abs/0801.4465}{{\tt 0801.4465}}].

\bibitem{Sanders:2023jkl}
J.~L. Sanders, \emph{{The period{\textendash}luminosity relation for Mira variables in the Milky Way using Gaia DR3: a further distance anchor for H0}}, \href{http://dx.doi.org/10.1093/mnras/stad1431}{\emph{Mon. Not. Roy. Astron. Soc.} {\bf 523} (2023) 2369--2398}, [\href{https://arxiv.org/abs/2304.01671}{{\tt 2304.01671}}].

\bibitem{sanders2024epoch}
J.~L. Sanders, D.~Kawata, N.~Matsunaga, M.~C. Sormani, L.~C. Smith, D.~Minniti et~al., \emph{{The epoch of the Milky Way's bar formation: dynamical modelling of Mira variables in the nuclear stellar disc}}, \href{http://dx.doi.org/10.1093/mnras/stae711}{\emph{Mon. Not. Roy. Astron. Soc.} {\bf 530} (2024) 2972--2993}, [\href{https://arxiv.org/abs/2311.00035}{{\tt 2311.00035}}].

\bibitem{Ireland:2008mn}
M.~J. Ireland, M.~Scholz and P.~R. Wood, \emph{{Dynamical Opacity-Sampling Models of Mira Variables. I: Modelling Description and Analysis of Approximations}}, \href{http://dx.doi.org/10.1111/j.1365-2966.2008.14037.x}{\emph{Mon. Not. Roy. Astron. Soc.} {\bf 391} (2011) 1994--2002}, [\href{https://arxiv.org/abs/0810.0560}{{\tt 0810.0560}}].

\bibitem{Ireland2011DynamicalOM}
M.~J. Ireland, M.~Scholz and P.~Wood, \emph{{Dynamical opacity-sampling models of Mira variables -- II. Time-dependent atmospheric structure and observable properties of four M-type model series}}, \href{http://dx.doi.org/10.1111/j.1365-2966.2011.19469.x}{\emph{Mon. Not. Roy. Astron. Soc.} {\bf 418} (2011) 114--128}, [\href{https://arxiv.org/abs/1107.3619}{{\tt 1107.3619}}].

\bibitem{Trabucchi2020ModellingLV}
M.~Trabucchi, P.~R. Wood, N.~Mowlavi, G.~Pastorelli, P.~Marigo, L.~Girardi et~al., \emph{{Modelling long-period variables -- II. Fundamental mode pulsation in the non-linear regime}}, \href{http://dx.doi.org/10.1093/mnras/staa3356}{\emph{Mon. Not. Roy. Astron. Soc.} {\bf 500} (2021) 1575--1591}, [\href{https://arxiv.org/abs/2010.13654}{{\tt 2010.13654}}].

\bibitem{de2022}
G.~De~Somma, M.~Marconi, R.~Molinaro, V.~Ripepi, S.~Leccia and I.~Musella, \emph{{An updated metal-dependent theoretical scenario for classical cepheids}}, \href{http://dx.doi.org/10.3847/1538-4365/ac7f3b}{\emph{Astrophys. J. Suppl.} {\bf 262} (2022) 25}, [\href{https://arxiv.org/abs/2206.11154}{{\tt 2206.11154}}].

\bibitem{passy2012}
J.-C. Passy, F.~Herwig and B.~Paxton, \emph{{The response of giant stars to dynamical-timescale mass loss}}, \href{http://dx.doi.org/10.1088/0004-637X/760/1/90}{\emph{Astrophys. J.} {\bf 760} (2012) 90}, [\href{https://arxiv.org/abs/1111.4202}{{\tt 1111.4202}}].

\bibitem{prialnik2000introduction}
D.~Prialnik, \emph{{An introduction to the theory of stellar structure and evolution}}.
\newblock Cambridge University Press, 2000.

\end{thebibliography}\endgroup

\end{document}